\documentclass[11pt]{article}
\usepackage{latexsym}
\usepackage{amsmath}
\usepackage{amssymb}
\usepackage{hyperref}
\hypersetup{
	colorlinks=true,
	linkcolor=cyan,
	filecolor=magenta,
	urlcolor=cyan,
	citecolor=cyan
}

\numberwithin{equation}{section}

\makeatletter
\newcommand\xleftrightarrow[2][]{%
	\ext@arrow 9999{\longleftrightarrowfill@}{#1}{#2}}
\newcommand\longleftrightarrowfill@{%
	\arrowfill@\leftarrow\relbar\rightarrow}
\makeatother

\title{
	Combined bosonic and fermionic T-duality of type II superstring with $\theta,\bar{\theta}$-dependent Rarita-Schwinger fields: a Swampland perspective
	\thanks{Work supported in part by the Serbian Ministry of Science, Technological Development and Innovation.}}
\author{S. Dedi\'c, B. Nikoli\'c, D. Obri\'c \thanks{email: sonjadedic@protonmail.com, bnikolic@ipb.ac.rs, dobric@ipb.ac.rs}\\
{\it Institute of Physics, University of Kragujevac, Radoja Domanovi\'ca 12, Serbia}\\
{\it Institute of Physics Belgrade, University of Belgrade, Pregrevica 118, Serbia}}
\date{}

\begin{document}

\maketitle

\begin{abstract}
What happens to superstring T-duality and emergent non-geometric superspace when target-space background fields are lifted off the on-shell supergravity equations of motion into the String Swampland? We address this question for the pure spinor type II superstring in the presence of Rarita-Schwinger gravitino fields depending linearly on the fermionic coordinates $\theta^\alpha$ and $\bar{\theta}^\alpha$, keeping all constant background components unconstrained. Applying the generalized Buscher procedure along both sequential duality paths, we prove that bosonic and fermionic T-dualities still commute and yield a unique non-local dual theory. At the canonical level, however, departing from on-shell supergravity vacua leaves sharp algebraic signatures alongside bosonic-coordinate-proportional fermionic non-anticommutativity. In particular, unconstrained gravitino couplings trigger anomalous winding-mode brackets and a new Grassmann-odd nonassociative sector that vanishes identically on the String Landscape.
\end{abstract}

\section{Introduction}

Understanding how noncommutative and nonassociative superspace geometries emerge from string and superstring dynamics has been a longstanding theme in mathematical physics. Early supersymmetric particle models proposed by Schwarz and van Nieuwenhuizen \cite{SchwarzvN1982} suggested that space-time coordinates might arise from nontrivial anticommutation relations among fundamental fermionic degrees of freedom. In the context of covariant superstring theory, de Boer, Grassi, and van Nieuwenhuizen \cite{deBoer2003} conjectured that deformative superspace algebras---specifically fermionic non-anticommutativity whose deformation tensor is linear in the bosonic coordinates---could originate from backgrounds carrying a linearly coordinate-dependent Ramond-Ramond (RR) field strength.

While open strings already acquire endpoint noncommutativity in constant metric and Kalb-Ramond backgrounds through mixed boundary conditions \cite{SeibergWitten1999}, closed strings have no endpoints and remain commutative in constant backgrounds \cite{BeckerBook,GSWBook}. For closed strings, noncommutativity and nonassociativity instead emerge as hallmarks of T-duality in coordinate-dependent (weakly curved) backgrounds \cite{Luest2010,Andriot2013,DNS2014Canonical,NO2018Fortschr,NO2019JHEP}. Standard T-duality maps string theories compactified on circles of radius $R$ and $\alpha'/R$ \cite{Alvarez1995,Giveon1994} and is systematically implemented on the worldsheet via the Buscher procedure \cite{Buscher1987,Buscher1988} along global translational isometries. In 2008, Berkovits and Maldacena \cite{BerkovitsMaldacena2008} (see also \cite{Beisert2008,BakhmatovBerman2010,Sfetsos2011,NS2017FermionicDouble}) extended T-duality to fermionic superspace directions $\theta^\alpha, \bar{\theta}^\alpha$, showing that fermionic Buscher dualization maps supersymmetric supergravity backgrounds into dual configurations with shifted RR fluxes and dilaton. When background fields depend explicitly on the coordinates being dualized, the standard Buscher prescription must be promoted to the generalized Buscher procedure \cite{DS2014Weakly,DNS2015Diagram}, in which coordinates inside background superfields are replaced by non-local line integrals of worldsheet covariant derivatives (invariant coordinates), and even when global shift symmetry is absent one can formulate an equivalent translation-invariant gauge-fixed auxiliary action from which the initial theory is recovered via the Lagrange multiplier equations of motion \cite{DS2015Absence}.

In recent works \cite{NOS2022RR,ON2022GeneralRR,NO2022Combined,DNO2026Double}, the conjecture of Ref.~\cite{deBoer2003} was tested systematically within the pure spinor formulation of the type II superstring \cite{BerkovitsHowe2002,Grassi2002Spectrum,Grassi2003BRST,Grassi2003Covariant,GrassiTamassia2004} for a background with constant metric, Kalb-Ramond, and gravitino fields and an RR flux $F^{\alpha\beta}(x) = f^{\alpha\beta} + C_\mu^{\alpha\beta} x^\mu$ linearly dependent on the bosonic coordinates $x^\mu$. Performing bosonic T-duality both with shift-isometry restrictions \cite{NOS2022RR} and in the general unconstrained RR case lacking global translational symmetry \cite{ON2022GeneralRR}, and subsequently performing combined bosonic and fermionic T-duality \cite{NO2022Combined} (as well as its double superspace formulation \cite{NO2024DoubleSpacePRD,DNO2026Double}), revealed noncommutative and nonassociative bosonic brackets $\{y_\mu, y_\nu\} \neq 0$ and mixed brackets $\{y_\mu, z_\alpha\} \neq 0$, $\{y_\mu, \bar{z}_\alpha\} \neq 0$, yet the dual fermionic coordinates remained strictly anticommuting, $\{z_\alpha, z_\beta\}_+ = \{\bar{z}_\alpha, \bar{z}_\beta\}_+ = 0$. As anticipated in the conclusions of Refs.~\cite{ON2022GeneralRR,NO2022Combined}, generating genuine fermionic non-anticommutativity requires starting from background superfields that depend explicitly on the fermionic coordinates $\theta^\alpha$ and $\bar{\theta}^\alpha$. In a companion investigation \cite{DNO_RS_Consist}, we demonstrated that an on-shell pure spinor type IIB supergravity background with $\theta,\bar{\theta}$-linear Rarita-Schwinger gravitino superfields indeed produces dual fermionic non-anticommutativity linearly proportional to the bosonic coordinates $x^\mu$.

When constructing worldsheet superstring sigma models in coordinate-dependent backgrounds, however, a deeper conceptual question arises: what is the physical meaning and theoretical utility of analyzing target-space background configurations that are {\it not} restricted to satisfy the full set of on-shell ten-dimensional supergravity equations of motion? In string theory, backgrounds that solve the complete target-space supergravity field equations---which on the worldsheet ensure exact quantum Weyl invariance and, in the pure spinor formalism, nilpotency and holomorphicity of the BRST currents \cite{BerkovitsHowe2002,GrassiTamassia2004}---define consistent on-shell string vacua belonging to the {\it String Landscape}. Yet as pioneered by Vafa \cite{Vafa2005Swampland} and Ooguri and Vafa \cite{OoguriVafa2006} (see Refs.~\cite{BrennanCartaVafa2017,Palti2019Swampland,vanBeest2022Swampland,AgmonBedroyaKangVafa2022} for comprehensive reviews), the String Landscape is embedded within a vastly larger {\it String Swampland}: the space of effective field theories and semiclassical background configurations that appear locally well-defined at the classical Lagrangian or sigma-model level, yet fail to admit a consistent ultraviolet completion into quantum gravity once global, anomaly, or worldsheet quantum consistency conditions are enforced. Identifying sharp algebraic and geometric criteria that demarcate the boundary between the Landscape and the Swampland---such as the absence of global symmetries, the Weak Gravity Conjecture, the Swampland Distance Conjecture \cite{OoguriVafa2006,BlumenhagenKlaewer2018}, and the AdS Swampland criteria \cite{LuestPaltiVafa2019}---has become a central research program in modern string theory.

The String Swampland perspective provides a direct and compelling motivation for investigating generalized T-duality in unconstrained background configurations that lie outside the on-shell target-space supergravity equations, for three closely connected reasons. First, generalized Buscher T-duality of coordinate-dependent backgrounds maps geometric target spaces into {\it non-geometric} $Q$- and $R$-flux backgrounds exhibiting worldsheet non-locality, coordinate noncommutativity, and nonassociativity \cite{Luest2010,Andriot2013,Plauschinn2019Review}. Determining which non-geometric flux configurations and effective supergravity gaugings genuinely belong to the String Landscape (for example, by admitting an exact asymmetric worldsheet conformal field theory or satisfying tadpole and Bianchi consistency conditions) and which reside in the String Swampland is a subtle and actively studied problem \cite{BlumenhagenFuchsPlauschinn2017,BlumenhagenKlaewer2018,Plauschinn2021Swampland}. Because T-duality acts directly on the two-dimensional worldsheet sigma model prior to restricting to low-energy effective solutions, performing T-dualization on general unconstrained backgrounds allows one to test which duality properties---such as the commutativity of bosonic and fermionic T-dualities and the emergence of non-(anti)commutative dual algebras---are robust kinematic features of the string worldsheet that persist off-shell into the Swampland, and which algebraic structures act as sharp diagnostics of departing from the on-shell Landscape \cite{DNO_RS_Consist}.

Second, worldsheet superstring sigma models are known to admit mathematically rich regimes beyond standard on-shell supergravity vacua. Prominent examples arise in integrable Yang-Baxter ($\eta$-)deformations and generalized T-dualities, where classical Green-Schwarz $\kappa$-symmetry and classical pure spinor BRST invariance do not uniquely enforce the standard ten-dimensional type II supergravity equations of motion, leading instead to broader ``partially off-shell'' or generalized supergravity equations that preserve worldsheet scale invariance while modifying standard Weyl invariance (unless lifted into a doubled-space formalism) \cite{Arutyunov2016GSE,WulffTseytlin2016,SakamotoSakataniYoshida2017,BenitezRivelles2019}. Third, within the Swampland program itself, the Rarita-Schwinger gravitino occupies a privileged role as the gauge field of local supersymmetry: the Gravitino Swampland Conjecture and Gravitino Distance Conjecture \cite{CribioriLuestScalisi2021,CastellanoFont2021} demonstrate that gravitino mass scales and background couplings cannot be decoupled or tuned arbitrarily without triggering light towers of Kaluza-Klein or winding states and signaling a breakdown of the effective theory. Studying a pure spinor worldsheet model in which the Rarita-Schwinger superfields carry general, unconstrained background components---in direct analogy to the unconstrained $x^\mu$-dependent RR background without global shift isometry analyzed via the auxiliary-action generalized Buscher procedure in Ref.~\cite{ON2022GeneralRR} (following Ref.~\cite{DS2015Absence})---therefore offers a clean analytical laboratory to contrast unconstrained ``Swampland-type'' (off-shell) backgrounds against consistent on-shell Landscape truncations \cite{DNO_RS_Consist} and isolate the exact imprint of the supergravity consistency equations on T-dual non-geometric superspace.

Guided by these considerations, in this paper we investigate combined bosonic and fermionic T-dualization of the pure spinor type II superstring in the presence of Rarita-Schwinger gravitino superfields carrying explicit linear dependence on $\theta^\alpha$ and $\bar{\theta}^\alpha$,
\begin{equation}
\bar{E}_\mu{}^\alpha(\theta) = \bar{\Psi}_\mu{}^\alpha + (\Gamma_\mu \theta)_\gamma f^{\gamma\alpha}\, , \qquad
E^\alpha{}_\mu(\bar{\theta}) = \Psi^\alpha{}_\mu + (\Gamma_\mu \bar{\theta})_\gamma f^{\alpha\gamma}\, ,
\end{equation}
motivated by the differential superfield relations of Ref.~\cite{GrassiTamassia2004}, which in ten-dimensional Majorana-Weyl superspace are compatible with symmetric chiral gamma matrices, $(\Gamma_\mu)_{\alpha\beta} = (\Gamma_\mu)_{\beta\alpha}$. Crucially, once the working pure spinor action is established via the standard leading-current approximation ($\Pi_\pm^\mu \to \partial_\pm x^\mu$, $d_\alpha \to \pi_\alpha$, $\bar{d}_\alpha \to \bar{\pi}_\alpha$, just as in Refs.~\cite{NOS2022RR,ON2022GeneralRR,NO2022Combined,DNO2026Double}), we keep all constant background tensors---the metric $G_{\mu\nu}$, Kalb-Ramond field $B_{\mu\nu}$, antisymmetric RR flux $f^{\alpha\beta} = -f^{\beta\alpha}$, and constant gravitino components $\Psi^\alpha{}_\mu, \bar{\Psi}_\mu{}^\alpha$---{\it completely general and unconstrained} by the on-shell target-space supergravity equations of motion. That is, unlike the on-shell Landscape model of Ref.~\cite{DNO_RS_Consist}, we do {\it not} impose algebraic gamma-tracelessness conditions such as $(\Gamma^\mu)_{\alpha\beta}\Pi_{+\mu\nu} = 0$, $(\Gamma_\mu)_{\alpha\beta} \Psi^\beta{}_\nu = 0$, $(\Gamma_\mu)_{\alpha\beta} \bar{\Psi}_\nu{}^\beta = 0$, or $(\Gamma_\mu)_{\alpha\beta} f^{\beta\gamma} (\Gamma_\nu)_{\gamma\delta} = 0$. Retaining all constant gravitino cross-terms in this off-shell Swampland-motivated regime makes the algebraic structure substantially richer than in the constrained setting:
\begin{enumerate}
\item Eliminating the fermionic momenta $\pi_\alpha, \bar{\pi}_\alpha$ in the bosonic T-dual action ${}^b S$ produces an effective inverse RR matrix $\left({}^b F^{-1}(\theta,\bar{\theta})\right)_{\alpha\beta}$ whose zeroth-order part $(\bar{f}^{-1})_{\alpha\beta}$ is the inverse of the non-antisymmetric improved RR tensor $\bar{f}^{\alpha\beta} = f^{\alpha\beta} + \frac{1}{2}\Psi^\alpha{}_\mu \Theta_-^{\mu\nu} \bar{\Psi}_\nu{}^\beta$, intertwined with the improved bosonic tensor $\breve{\Pi}_{+\mu\nu} = \Pi_{+\mu\nu} + \frac{1}{2}\bar{\Psi}_\mu{}^\alpha (f^{-1})_{\alpha\beta}\Psi^\beta{}_\nu$ and its inverse $\breve{\Theta}_-^{\mu\nu}$.
\item Along the two duality paths---Path~1 ($S \to {}^b S \to {}^{bf} S$) and Path~2 ($S \to {}^f S \to {}^{fb} S$)---locality breaks down at {\it different} intermediate stages: ${}^b S$ is purely local because the initial background is independent of $x^\mu$, whereas ${}^f S$ is already non-local and, in the general unconstrained background, its non-local arguments $\Delta U_f^{(0)}, \Delta \bar{U}_f^{(0)}$ acquire explicit chiral integrals of $\partial_\pm x^\mu$ multiplied by $\Psi^\alpha{}_\mu$ and $\bar{\Psi}_\mu{}^\alpha$. Proving that ${}^{bf} S = {}^{fb} S$ and that all transformation laws match requires both Grassmann Sherman-Morrison-Woodbury matrix identities and an exact cancellation of chiral bosonic variation terms during the second step ${}^f S \to {}^{fb} S$.
\item At the canonical level, dualizing the $\theta, \bar{\theta}$-dependent Rarita-Schwinger background yields non-vanishing fermionic anticommutators $\{z_\alpha(\sigma), z_\beta(\bar{\sigma})\}_+$ and $\{\bar{z}_\alpha(\sigma), \bar{z}_\beta(\bar{\sigma})\}_+$ proportional to the bosonic coordinates $x^\mu$, realizing a concrete string-theoretic version of the de Boer--Grassi--van Nieuwenhuizen mechanism, together with nonassociative graded Jacobiators---including mixed two-boson/one-fermion Jacobiators $\mathcal{J}(y_{\mu_1}, y_{\mu_2}, z_\alpha)$ and $\mathcal{J}(y_{\mu_1}, y_{\mu_2}, \bar{z}_\alpha)$ proportional to $(\Gamma_{[\mu_2})_{\alpha\gamma}\bar{\Psi}_{\mu_1]}{}^\gamma$ and $(\Gamma_{[\mu_2})_{\alpha\gamma}\Psi^\gamma{}_{\mu_1]}$ that exist exclusively when $\Psi, \bar{\Psi}$ are unconstrained.
\end{enumerate}

The paper is organized as follows. In Section~2 we formulate the pure spinor type II superstring action with $\theta, \bar{\theta}$-dependent Rarita-Schwinger fields in general unconstrained constant backgrounds, integrate out $\pi_\alpha, \bar{\pi}_\alpha$, and fix the residual chiral fermionic gauge invariance via the BRST formalism with a general invertible matrix $\alpha^{\alpha\beta}$. In Section~3 we execute Path~1 ($S \to {}^b S \to {}^{bf} S$), deriving the bosonic T-dual action, its second-order form via Sherman-Morrison-Woodbury identities, the generalized Buscher fermionic T-dualization with local fermionic $\beta$-functions, and all dual background fields. In Section~4 we carry out Path~2 ($S \to {}^f S \to {}^{fb} S$), carefully tracking the chiral $\partial_\pm x^\mu$ dependence in ${}^f S$, proving exact commutativity ${}^{bf} S = {}^{fb} S$ at both the action and field levels, and showing how the on-shell constrained Landscape background \cite{DNO_RS_Consist} emerges as a special limit. In Section~5 we derive all equal-$\tau$ graded Poisson brackets, closed-string winding specializations, and graded Jacobiators. Section~6 summarizes our conclusions, interprets our findings from the String Swampland perspective, and outlines the double superspace formulation as a future direction. Technical derivations of the local $\beta^\pm$ functions and double-$\sigma$ bracket integrations are given in Appendices~A and~B.

\section{Pure spinor type II superstring action and BRST gauge fixing}

In this section we introduce the covariant pure spinor sigma model of the type II superstring \cite{BerkovitsHowe2002,Grassi2002Spectrum,Grassi2003BRST,Grassi2003Covariant,GrassiTamassia2004}, specify our $\theta,\bar{\theta}$-dependent Rarita-Schwinger superfields in a general constant background, transition to the second-order formalism by eliminating the fermionic canonical momenta, and perform BRST gauge fixing of the chiral fermionic shift symmetry.

\subsection{General form of the pure spinor type II superstring action}

The sigma-model action of the type II superstring in a curved supergravity background is written as \cite{GrassiTamassia2004}
\begin{equation}\label{eq:S_general}
S = S_0 + V_{SG}\, ,
\end{equation}
where $S_0$ describes propagation in flat superspace,
\begin{equation}\label{eq:S0}
S_0 = \int_{\Sigma} d^2\xi \left( \frac{\kappa}{2} \eta_{\mu\nu} \partial_m x^\mu \partial_n x^\nu \eta^{mn} - \pi_\alpha \partial_- \theta^\alpha + \partial_+ \bar{\theta}^\alpha \bar{\pi}_\alpha \right) + S_\lambda + S_{\bar{\lambda}}\, ,
\end{equation}
and $V_{SG}$ represents the integrated massless type II supergravity vertex operator,
\begin{equation}\label{eq:VSG}
V_{SG} = \int_{\Sigma} d^2\xi \, (X^T)^M A_{MN} \bar{X}^N\, .
\end{equation}
Here $\kappa = \frac{1}{2\pi\alpha'}$ is the string tension, the worldsheet $\Sigma$ is parameterized by $\xi^m = (\xi^0 = \tau, \xi^1 = \sigma)$ with flat worldsheet metric $\eta_{mn} = \mathrm{diag}(1,-1)$, and we use light-cone worldsheet coordinates $\xi^\pm = \frac{1}{2}(\tau \pm \sigma)$ with partial derivatives $\partial_\pm = \partial_\tau \pm \partial_\sigma$ (so that $\partial_\tau = \frac{1}{2}(\partial_+ + \partial_-)$ and $\partial_\sigma = \frac{1}{2}(\partial_+ - \partial_-)$). Target superspace is spanned by ten bosonic coordinates $x^\mu$ ($\mu = 0,1,\dots,9$) and two Majorana-Weyl spinor coordinates $\theta^\alpha, \bar{\theta}^\alpha$ ($\alpha = 1,2,\dots,16$), each having $16$ real components (of the same chirality for type IIB and opposite chirality for type IIA), while $\pi_\alpha$ and $\bar{\pi}_\alpha$ denote their canonically conjugate fermionic momenta.

The ghost actions $S_\lambda$ and $S_{\bar{\lambda}}$ in (\ref{eq:S0}) describe free bosonic pure spinors $\lambda^\alpha, \bar{\lambda}^\alpha$ and their conjugate momenta $\omega_\alpha, \bar{\omega}_\alpha$,
\begin{equation}\label{eq:S_lambda}
S_\lambda = \int_{\Sigma} d^2\xi \, \omega_\alpha \partial_- \lambda^\alpha\, , \qquad
S_{\bar{\lambda}} = \int_{\Sigma} d^2\xi \, \bar{\omega}_\alpha \partial_+ \bar{\lambda}^\alpha\, ,
\end{equation}
subject to the pure spinor constraints
\begin{equation}\label{eq:pure_spinor_constraint}
\lambda^\alpha (\Gamma^\mu)_{\alpha\beta} \lambda^\beta = \bar{\lambda}^\alpha (\Gamma^\mu)_{\alpha\beta} \bar{\lambda}^\beta = 0\, .
\end{equation}

In (\ref{eq:VSG}), the supersymmetric worldsheet currents are organized into the supervectors
\begin{equation}\label{eq:X_vectors}
X^M = \begin{pmatrix}
\partial_+ \theta^\alpha \\
\Pi_+^\mu \\
d_\alpha \\
\frac{1}{2} N_+^{\kappa\lambda}
\end{pmatrix}, \qquad
\bar{X}^N = \begin{pmatrix}
\partial_- \bar{\theta}^\beta \\
\Pi_-^\nu \\
\bar{d}_\beta \\
\frac{1}{2} \bar{N}_-^{\rho\sigma}
\end{pmatrix},
\end{equation}
coupled through the background superfield supermatrix
\begin{equation}\label{eq:A_supermatrix}
A_{MN} = \begin{bmatrix}
A_{\alpha\beta} & A_{\alpha\nu} & E_\alpha{}^\beta & \Omega_{\alpha,\rho\sigma} \\
A_{\mu\beta} & A_{\mu\nu} & \bar{E}_\mu{}^\beta & \Omega_{\mu,\rho\sigma} \\
E^\alpha{}_\beta & E^\alpha{}_\nu & P^{\alpha\beta} & C^\alpha{}_{\rho\sigma} \\
\Omega_{\kappa\lambda,\beta} & \Omega_{\kappa\lambda,\nu} & \bar{C}_{\kappa\lambda}{}^\beta & S_{\kappa\lambda,\rho\sigma}
\end{bmatrix}.
\end{equation}
The explicit components of $X^M$ and $\bar{X}^N$ read \cite{GrassiTamassia2004}
\begin{align}
\Pi_+^\mu &= \partial_+ x^\mu + \frac{1}{2} \theta^\alpha (\Gamma^\mu)_{\alpha\beta} \partial_+ \theta^\beta\, , \qquad
\Pi_-^\mu = \partial_- x^\mu + \frac{1}{2} \bar{\theta}^\alpha (\Gamma^\mu)_{\alpha\beta} \partial_- \bar{\theta}^\beta\, , \label{eq:Pi_currents}\\[4pt]
d_\alpha &= \pi_\alpha - \frac{1}{2} (\Gamma_\mu \theta)_\alpha \left[ \partial_+ x^\mu + \frac{1}{4} (\theta \Gamma^\mu \partial_+ \theta) \right]\, , \nonumber\\[2pt]
\bar{d}_\alpha &= \bar{\pi}_\alpha - \frac{1}{2} (\Gamma_\mu \bar{\theta})_\alpha \left[ \partial_- x^\mu + \frac{1}{4} (\bar{\theta} \Gamma^\mu \partial_- \bar{\theta}) \right]\, , \label{eq:d_currents}\\[4pt]
N_+^{\kappa\lambda} &= \frac{1}{2} \omega_\alpha (\Gamma^{[\kappa\lambda]})^\alpha{}_\beta \lambda^\beta\, , \qquad
\bar{N}_-^{\rho\sigma} = \frac{1}{2} \bar{\omega}_\alpha (\Gamma^{[\rho\sigma]})^\alpha{}_\beta \bar{\lambda}^\beta\, . \label{eq:N_currents}
\end{align}
In $A_{MN}$, all superfields admit an expansion in powers of $\theta^\alpha$ and $\bar{\theta}^\alpha$ with $x^\mu$-dependent coefficients. The central $2 \times 2$ block $(A_{\mu\nu}, \bar{E}_\mu{}^\beta, E^\alpha{}_\nu, P^{\alpha\beta})$ comprises the physical superfields whose lowest components are the target-space metric perturbation, Kalb-Ramond two-form, Rarita-Schwinger gravitini, and RR bispinor flux; the first row and column contain auxiliary superfields expressible in terms of physical ones, while the fourth row and column encode supercovariant spin-connection and curvature superfields \cite{GrassiTamassia2004}.

\subsection{Choice of background fields in the general unconstrained setting}

As discussed in the Introduction, dualizing a background whose RR flux depends linearly on $x^\mu$ while remaining independent of $\theta^\alpha, \bar{\theta}^\alpha$ does not deform the anticommutator of dual fermionic coordinates \cite{NOS2022RR,ON2022GeneralRR,NO2022Combined}. Here we instead consider a background in which the auxiliary superfields and curvature superfields vanish, the dilaton $\Phi$ is constant (absorbed into the RR flux normalization), the metric perturbation $g_{\mu\nu}$, Kalb-Ramond field $B_{\mu\nu}$, and RR bispinor $f^{\alpha\beta}$ are nonzero constants, and the Rarita-Schwinger superfields $\bar{E}_\mu{}^\alpha(\theta)$ and $E^\alpha{}_\mu(\bar{\theta})$ depend linearly on $\theta^\alpha$ and $\bar{\theta}^\alpha$:
\begin{equation}\label{eq:A_choice}
A_{MN} = \begin{bmatrix}
0 & 0 & 0 & 0 \\
0 & \kappa\left(\frac{1}{2} g_{\mu\nu} + B_{\mu\nu}\right) & \bar{E}_\mu{}^\beta(\theta) & 0 \\
0 & -E^\alpha{}_\nu(\bar{\theta}) & \frac{2}{\kappa} f^{\alpha\beta} & 0 \\
0 & 0 & 0 & 0
\end{bmatrix}\, ,
\end{equation}
with
\begin{equation}\label{eq:E_ansatz}
\bar{E}_\mu{}^\alpha(\theta) = \bar{\Psi}_\mu{}^\alpha + (\Gamma_\mu \theta)_\gamma f^{\gamma\alpha}\, , \qquad
E^\alpha{}_\mu(\bar{\theta}) = \Psi^\alpha{}_\mu + (\Gamma_\mu \bar{\theta})_\gamma f^{\alpha\gamma}\, ,
\end{equation}
where $\Psi^\alpha{}_\mu$ and $\bar{\Psi}_\mu{}^\alpha$ are constant Grassmann-odd Majorana-Weyl gravitino fields.

The linear dependence in (\ref{eq:E_ansatz}) is motivated by the superfield differential relations of Ref.~\cite{GrassiTamassia2004},
\begin{equation}\label{eq:D_E_relations}
D_\alpha E^\beta{}_\mu = 0\, , \quad \bar{D}_\alpha \bar{E}_\mu{}^\beta = 0\, , \quad
D_\alpha \bar{E}_\mu{}^\beta - (\Gamma_\mu)_{\alpha\gamma} f^{\gamma\beta} = 0\, , \quad
\bar{D}_\alpha E^\beta{}_\mu - (\Gamma_\mu)_{\alpha\gamma} f^{\beta\gamma} = 0\, ,
\end{equation}
where $D_\alpha = \frac{\partial}{\partial \theta^\alpha} + \frac{1}{2}(\Gamma_\mu \theta)_\alpha \frac{\partial}{\partial x^\mu}$ and $\bar{D}_\alpha = \frac{\partial}{\partial \bar{\theta}^\alpha} + \frac{1}{2}(\Gamma_\mu \bar{\theta})_\alpha \frac{\partial}{\partial x^\mu}$. Substituting (\ref{eq:E_ansatz}) (with $(\Gamma_\mu \theta)_\gamma \equiv (\Gamma_\mu)_{\gamma\delta}\theta^\delta$) into (\ref{eq:D_E_relations}) shows that (\ref{eq:D_E_relations}) holds identically provided the chiral gamma matrices are symmetric,
\begin{equation}\label{eq:Gamma_sym}
(\Gamma_\mu)_{\alpha\beta} = (\Gamma_\mu)_{\beta\alpha}\, ,
\end{equation}
which is indeed a standard property of the ten-dimensional Majorana-Weyl representation (so that $(\Gamma_\mu \theta)_\gamma = (\Gamma_\mu)_{\gamma\delta}\theta^\delta = \theta^\delta (\Gamma_\mu)_{\delta\gamma}$ without ambiguity).

In a strict on-shell supergravity truncation with vanishing auxiliary and curvature superfields---corresponding to the consistent String Landscape background analyzed in Ref.~\cite{DNO_RS_Consist}---the full BRST nilpotency equations of Ref.~\cite{GrassiTamassia2004} additionally impose algebraic gamma-tracelessness constraints $\Gamma^\mu \Pi_{+\mu\nu} = \Gamma^\nu \Pi_{+\mu\nu} = 0$, $(\Gamma^\mu)_{\alpha\beta} \bar{E}_\mu{}^\gamma = (\Gamma^\mu)_{\alpha\beta} E^\gamma{}_\mu = 0$, and $(\Gamma_\mu)_{\alpha\beta} E^\beta{}_\nu = (\Gamma_\mu)_{\alpha\beta} \bar{E}_\nu{}^\beta = 0$. In the present work, however, motivated by the String Swampland perspective outlined in Section~1 and following the general-background philosophy of Refs.~\cite{NOS2022RR,ON2022GeneralRR,NO2022Combined,DNO2026Double}, we pass to the quadratic/cubic pure spinor sigma model by retaining only the leading terms in the worldsheet currents (\ref{eq:Pi_currents})--(\ref{eq:d_currents}),
\begin{equation}\label{eq:current_approx}
\Pi_\pm^\mu \to \partial_\pm x^\mu\, , \qquad d_\alpha \to \pi_\alpha\, , \qquad \bar{d}_\alpha \to \bar{\pi}_\alpha\, ,
\end{equation}
and {\it keep all constant background fields $\Pi_{+\mu\nu}$, $\Psi^\alpha{}_\mu$, $\bar{\Psi}_\mu{}^\alpha$, and $f^{\alpha\beta}$ completely general and unconstrained} thereafter. In particular, we do {\it not} set $(\Gamma_\mu)_{\alpha\beta}\Psi^\beta{}_\nu$, $(\Gamma_\mu)_{\alpha\beta}\bar{\Psi}_\nu{}^\beta$, or $(\Gamma_\mu)_{\alpha\beta} f^{\beta\gamma} (\Gamma_\nu)_{\gamma\delta}$ to zero, thereby probing off-shell Swampland-type deformations of the pure spinor background. Furthermore, analogous to the diluted-flux (infinitesimal $C_\mu^{\alpha\beta}$) approximation of Refs.~\cite{NOS2022RR,ON2022GeneralRR,NO2022Combined,DNO2026Double}, throughout all subsequent derivations we work in the {\it linear-order approximation} with respect to the $\theta^\alpha, \bar{\theta}^\alpha$-dependent perturbations
\begin{equation}\label{eq:DeltaE_def}
\Delta \bar{E}_\mu{}^\alpha(\theta) \equiv (\Gamma_\mu \theta)_\gamma f^{\gamma\alpha}\, , \qquad
\Delta E^\alpha{}_\mu(\bar{\theta}) \equiv (\Gamma_\mu \bar{\theta})_\gamma f^{\alpha\gamma} = f^{\alpha\gamma} (\Gamma_\mu \bar{\theta})_\gamma\, ,
\end{equation}
retaining all zeroth-order (constant) terms of arbitrary order in $\Psi^\alpha{}_\mu, \bar{\Psi}_\mu{}^\alpha$ and all terms linear in $\Delta \bar{E}_\mu{}^\alpha(\theta)$ and $\Delta E^\alpha{}_\mu(\bar{\theta})$, while neglecting quadratic $\mathcal{O}(\theta\bar{\theta})$ and higher powers of the coordinate-dependent pieces.

We assume throughout that the constant RR bispinor $f^{\alpha\beta}$ is invertible and antisymmetric,
\begin{equation}\label{eq:f_antisym}
f^{\alpha\beta} = -f^{\beta\alpha}\, , \qquad (f^{-1})_{\alpha\beta} = -(f^{-1})_{\beta\alpha}\, ,
\end{equation}
where $(f^{-1})_{\alpha\beta}$ denotes the standard matrix inverse of $f^{\alpha\beta}$, satisfying
\begin{equation}\label{eq:f_inv_identities}
f^{\gamma\beta} (f^{-1})_{\beta\alpha} = \delta^\gamma_\alpha\, , \qquad
(f^{-1})_{\beta\alpha} f^{\alpha\gamma} = \delta_\beta^\gamma\, , \qquad
(f^{-1})_{\alpha\beta} f^{\alpha\gamma} = (f^{-1})_{\beta\alpha} f^{\gamma\alpha} = -\delta_\beta^\gamma\, .
\end{equation}
Since the fourth row and column of (\ref{eq:A_choice}) vanish, the pure spinor ghost actions $S_\lambda$ and $S_{\bar{\lambda}}$ decouple completely and will be omitted henceforth. Substituting (\ref{eq:A_choice}) and (\ref{eq:current_approx}) into (\ref{eq:S_general})--(\ref{eq:VSG}) yields our starting first-order action:
\begin{align}\label{eq:S_1st_order}
S = \int_{\Sigma} d^2\xi \Big[ & \kappa \Pi_{+\mu\nu} \partial_+ x^\mu \partial_- x^\nu
- \pi_\alpha \left( \partial_- \theta^\alpha + E^\alpha{}_\nu(\bar{\theta}) \partial_- x^\nu \right)
+ \left( \partial_+ \bar{\theta}^\alpha + \partial_+ x^\mu \bar{E}_\mu{}^\alpha(\theta) \right) \bar{\pi}_\alpha \nonumber\\
& + \frac{2}{\kappa} \pi_\alpha f^{\alpha\beta} \bar{\pi}_\beta \Big]\, ,
\end{align}
where we introduced the standard combinations of the total metric $G_{\mu\nu} = \eta_{\mu\nu} + g_{\mu\nu}$ and Kalb-Ramond field $B_{\mu\nu} = -B_{\nu\mu}$,
\begin{equation}\label{eq:Pi_pm_def}
\Pi_{\pm\mu\nu} = B_{\mu\nu} \pm \frac{1}{2} G_{\mu\nu}\, .
\end{equation}

\subsection{Elimination of fermionic momenta \texorpdfstring{$\pi_\alpha$ and $\bar{\pi}_\alpha$}{pi and bar pi}}

In the action (\ref{eq:S_1st_order}), the fermionic canonical momenta $\pi_\alpha$ and $\bar{\pi}_\alpha$ enter algebraically without worldsheet derivatives and can be integrated out via their equations of motion. Taking the left Grassmann variation with respect to $\pi_\alpha$ and the right Grassmann variation with respect to $\bar{\pi}_\beta$, we obtain
\begin{align}
\frac{\delta_L S}{\delta \pi_\alpha} &= -\left( \partial_- \theta^\alpha + E^\alpha{}_\nu(\bar{\theta}) \partial_- x^\nu \right) + \frac{2}{\kappa} f^{\alpha\beta} \bar{\pi}_\beta = 0\, , \label{eq:eom_pi_S}\\[4pt]
\frac{\delta_R S}{\delta \bar{\pi}_\beta} &= \left( \partial_+ \bar{\theta}^\beta + \partial_+ x^\mu \bar{E}_\mu{}^\beta(\theta) \right) + \frac{2}{\kappa} \pi_\alpha f^{\alpha\beta} = 0\, . \label{eq:eom_pibar_S}
\end{align}
Using (\ref{eq:f_inv_identities}), equations (\ref{eq:eom_pi_S})--(\ref{eq:eom_pibar_S}) solve to
\begin{align}
\bar{\pi}_\beta &= \frac{\kappa}{2} (f^{-1})_{\beta\alpha} \left( \partial_- \theta^\alpha + E^\alpha{}_\nu(\bar{\theta}) \partial_- x^\nu \right)\, , \label{eq:sol_pibar_S}\\[4pt]
\pi_\alpha &= -\frac{\kappa}{2} \left( \partial_+ \bar{\theta}^\beta + \partial_+ x^\mu \bar{E}_\mu{}^\beta(\theta) \right) (f^{-1})_{\beta\alpha}\, . \label{eq:sol_pi_S}
\end{align}
Substituting (\ref{eq:sol_pibar_S})--(\ref{eq:sol_pi_S}) back into (\ref{eq:S_1st_order}), the first two fermionic terms each contribute $+\frac{\kappa}{2}(\partial_+ \bar{\theta}^\beta + \partial_+ x^\mu \bar{E}_\mu{}^\beta)(f^{-1})_{\beta\alpha}(\partial_- \theta^\alpha + E^\alpha{}_\nu \partial_- x^\nu)$ while $\frac{2}{\kappa}\pi_\alpha f^{\alpha\beta_1}\bar{\pi}_{\beta_1}$ contributes $-\frac{\kappa}{2}(\partial_+ \bar{\theta}^\beta + \partial_+ x^\mu \bar{E}_\mu{}^\beta)(f^{-1})_{\beta\alpha}(\partial_- \theta^\alpha + E^\alpha{}_\nu \partial_- x^\nu)$, leaving (after relabeling dummy spinor indices $\beta \leftrightarrow \alpha$)
\begin{align}\label{eq:S_2nd_order_no_gf}
S = \kappa \int_{\Sigma} d^2\xi \Big[ & \Pi_{+\mu\nu} \partial_+ x^\mu \partial_- x^\nu \nonumber\\
& + \frac{1}{2} \left( \partial_+ \bar{\theta}^\alpha + \partial_+ x^\mu \bar{E}_\mu{}^\alpha(\theta) \right) (f^{-1})_{\alpha\beta} \left( \partial_- \theta^\beta + E^\beta{}_\nu(\bar{\theta}) \partial_- x^\nu \right) \Big]\, .
\end{align}

Using (\ref{eq:E_ansatz}) and (\ref{eq:f_inv_identities}), notice how $(f^{-1})_{\alpha\beta}$ contracts cleanly with the $\theta,\bar{\theta}$-dependent perturbations:
\begin{equation}\label{eq:E_finv_contractions}
\bar{E}_\mu{}^\alpha(\theta) (f^{-1})_{\alpha\beta} = \bar{\Psi}_\mu{}^\alpha (f^{-1})_{\alpha\beta} + (\Gamma_\mu \theta)_\beta\, , \qquad
(f^{-1})_{\alpha\beta} E^\beta{}_\nu(\bar{\theta}) = (f^{-1})_{\alpha\beta} \Psi^\beta{}_\nu + (\Gamma_\nu \bar{\theta})_\alpha\, .
\end{equation}
Expanding (\ref{eq:S_2nd_order_no_gf}) to linear order in $\theta^\alpha, \bar{\theta}^\alpha$ therefore yields
\begin{align}\label{eq:S_2nd_expanded}
S = \kappa \int_{\Sigma} d^2\xi \Big[ & \bar{\Pi}_{+\mu\nu}(\theta,\bar{\theta}) \partial_+ x^\mu \partial_- x^\nu + \frac{1}{2} \partial_+ \bar{\theta}^\alpha (f^{-1})_{\alpha\beta} \partial_- \theta^\beta \nonumber\\
& + \frac{1}{2} \partial_+ x^\mu \left( \bar{\Psi}_\mu{}^\alpha (f^{-1})_{\alpha\beta} + (\Gamma_\mu \theta)_\beta \right) \partial_- \theta^\beta \nonumber\\
& + \frac{1}{2} \partial_+ \bar{\theta}^\alpha \left( (f^{-1})_{\alpha\beta} \Psi^\beta{}_\nu + (\Gamma_\nu \bar{\theta})_\alpha \right) \partial_- x^\nu \Big]\, ,
\end{align}
where the improved bosonic tensor $\bar{\Pi}_{+\mu\nu}(\theta,\bar{\theta})$ to linear order in $\theta, \bar{\theta}$ reads
\begin{equation}\label{eq:Pibar_def}
\bar{\Pi}_{+\mu\nu}(\theta,\bar{\theta}) \equiv \Pi_{+\mu\nu} + \frac{1}{2} \bar{E}_\mu{}^\alpha(\theta) (f^{-1})_{\alpha\beta} E^\beta{}_\nu(\bar{\theta})
= \breve{\Pi}_{+\mu\nu} + \frac{1}{2} (\Gamma_\mu \theta)_\beta \Psi^\beta{}_\nu + \frac{1}{2} \bar{\Psi}_\mu{}^\alpha (\Gamma_\nu \bar{\theta})_\alpha\, ,
\end{equation}
and its constant (zeroth-order) part is
\begin{equation}\label{eq:Pibreve_def}
\breve{\Pi}_{+\mu\nu} \equiv \Pi_{+\mu\nu} + \frac{1}{2} \bar{\Psi}_\mu{}^\alpha (f^{-1})_{\alpha\beta} \Psi^\beta{}_\nu\, .
\end{equation}
Observe that in the general unconstrained background the last two terms in (\ref{eq:Pibar_def}) do {\it not} vanish, so the effective bosonic coupling $\bar{\Pi}_{+\mu\nu}(\theta,\bar{\theta})$ itself depends linearly on $\theta^\alpha$ and $\bar{\theta}^\alpha$.

\subsection{BRST gauge fixing of chiral fermionic shift symmetry}

Before fermionic T-dualization can be applied, we note as in Refs.~\cite{NS2017FermionicDouble,NO2022Combined,DNO2026Double} that the kinetic sector of (\ref{eq:S_2nd_order_no_gf}) lacks worldsheet derivatives $\partial_+ \theta^\alpha$ and $\partial_- \bar{\theta}^\alpha$. At zeroth order in the coordinate-dependent perturbations, the action possesses the local chiral fermionic shift invariance
\begin{equation}\label{eq:chiral_gauge_sym}
\delta \theta^\alpha = \epsilon^\alpha(\sigma^+)\, , \qquad \delta \bar{\theta}^\alpha = \bar{\epsilon}^\alpha(\sigma^-)\, , \qquad (\sigma^\pm = \tau \pm \sigma)\, .
\end{equation}
To render the fermionic kinetic operator non-degenerate and prepare the action for Buscher dualization along $\theta^\alpha, \bar{\theta}^\alpha$, we fix this symmetry via the BRST formalism \cite{NS2017FermionicDouble,DNO2026Double}. Promoting the Grassmann-odd local parameters $\epsilon^\alpha, \bar{\epsilon}^\alpha$ to Grassmann-even ghost fields $c^\alpha(\sigma^+), \bar{c}^\alpha(\sigma^-)$ and introducing Grassmann-even anti-ghosts $C_\alpha, \bar{C}_\alpha$ alongside Grassmann-odd Nakanishi-Lautrup auxiliary fields $b_{+\alpha}, \bar{b}_{-\alpha}$, the nilpotent Grassmann-odd BRST differential $s$ ($s^2 = 0$, $s(AB) = (sA)B + (-1)^{|A|} A(sB)$) acts via
\begin{equation}\label{eq:BRST_trans}
s \theta^\alpha = c^\alpha(\sigma^+)\, , \quad s \bar{\theta}^\alpha = \bar{c}^\alpha(\sigma^-)\, , \quad
s C_\alpha = -b_{+\alpha}\, , \quad s \bar{C}_\alpha = \bar{b}_{-\alpha}\, , \quad
s b_{+\alpha} = 0\, , \quad s \bar{b}_{-\alpha} = 0\, .
\end{equation}
Choosing the gauge fermion \cite{NS2017FermionicDouble,NO2022Combined,DNO2026Double}
\begin{equation}\label{eq:gauge_fermion}
\Psi_{\mathrm{BRST}} = \frac{\kappa}{2} \int_{\Sigma} d^2\xi \left[ \bar{C}_\alpha \left( \partial_+ \theta^\alpha + \frac{1}{2} \alpha^{\alpha\beta} b_{+\beta} \right) + \left( \partial_- \bar{\theta}^\alpha + \frac{1}{2} \bar{b}_{-\beta} \alpha^{\beta\alpha} \right) C_\alpha \right]\, ,
\end{equation}
where $\alpha^{\alpha\beta}$ is an arbitrary constant invertible matrix (with $(\alpha^T)^{\alpha\beta} = \alpha^{\beta\alpha}$ kept distinct from $\alpha^{\alpha\beta}$), we obtain $s \Psi_{\mathrm{BRST}} = S_{gf} + S_{FP}$, with
\begin{align}
S_{gf} &= \frac{\kappa}{2} \int_{\Sigma} d^2\xi \left[ \bar{b}_{-\alpha} \partial_+ \theta^\alpha + \partial_- \bar{\theta}^\alpha b_{+\alpha} + \bar{b}_{-\alpha} \alpha^{\alpha\beta} b_{+\beta} \right]\, , \label{eq:Sgf_aux}\\[4pt]
S_{FP} &= \frac{\kappa}{2} \int_{\Sigma} d^2\xi \left[ \bar{C}_\alpha \partial_+ c^\alpha + (\partial_- \bar{c}^\alpha) C_\alpha \right]\, . \label{eq:SFP}
\end{align}
The Faddeev-Popov ghost term $S_{FP}$ decouples completely from the matter coordinates and will be dropped. Eliminating the auxiliary fields $\bar{b}_{-\alpha}$ and $b_{+\alpha}$ from (\ref{eq:Sgf_aux}) via their algebraic equations of motion,
\begin{equation}\label{eq:NL_sol}
\bar{b}_{-\alpha} = -\partial_- \bar{\theta}^\beta (\alpha^{-1})_{\beta\alpha}\, , \qquad
b_{+\alpha} = -(\alpha^{-1})_{\alpha\beta} \partial_+ \theta^\beta\, ,
\end{equation}
produces the BRST gauge-fixing action
\begin{equation}\label{eq:Sgf}
S_{gf} = -\frac{\kappa}{2} \int_{\Sigma} d^2\xi \, \partial_- \bar{\theta}^\alpha (\alpha^{-1})_{\alpha\beta} \partial_+ \theta^\beta\, .
\end{equation}
Adding (\ref{eq:Sgf}) to (\ref{eq:S_2nd_order_no_gf}), we arrive at the complete gauge-fixed second-order starting action
\begin{align}\label{eq:S_full}
S_{\mathrm{full}} \equiv S + S_{gf} = \kappa \int_{\Sigma} d^2\xi \Big[ & \Pi_{+\mu\nu} \partial_+ x^\mu \partial_- x^\nu - \frac{1}{2} \partial_- \bar{\theta}^\alpha (\alpha^{-1})_{\alpha\beta} \partial_+ \theta^\beta \nonumber\\
& + \frac{1}{2} \left( \partial_+ \bar{\theta}^\alpha + \partial_+ x^\mu \bar{E}_\mu{}^\alpha(\theta) \right) (f^{-1})_{\alpha\beta} \left( \partial_- \theta^\beta + E^\beta{}_\nu(\bar{\theta}) \partial_- x^\nu \right) \Big]\, .
\end{align}

\section{Path 1: Bosonic then fermionic T-dualization (\texorpdfstring{$S \to {}^b S \to {}^{bf} S$}{S -> bS -> bfS})}

In this section we perform full T-dualization along the first duality path: we first dualize along all bosonic coordinates $x^\mu$ to obtain ${}^b S$, transition to its gauge-fixed second-order representation using Sherman-Morrison-Woodbury identities, and then apply the five-step generalized Buscher procedure along all fermionic coordinates $\theta^\alpha, \bar{\theta}^\alpha$ to derive ${}^{bf} S$.

\subsection{Bosonic T-dualization in the first-order formalism (\texorpdfstring{$S \to {}^b S$}{S -> bS})}

Because all background fields in the first-order action (\ref{eq:S_1st_order}) are independent of $x^\mu$, the theory enjoys an exact global bosonic translational isometry $x^\mu \to x^\mu + a^\mu$. Following the standard Buscher procedure for pure spinor superstrings \cite{Buscher1987,Buscher1988,NS2010Const}, we localize this shift symmetry by replacing worldsheet derivatives $\partial_\pm x^\mu$ with covariant derivatives
\begin{equation}\label{eq:D_bos}
\partial_\pm x^\mu \to D_\pm x^\mu = \partial_\pm x^\mu + v_\pm^\mu\, ,
\end{equation}
and enforce flatness of the worldsheet gauge potentials $v_\pm^\mu$ via Lagrange multipliers $y_\mu$:
\begin{equation}\label{eq:Sadd_bos}
S_{add}^b = \frac{\kappa}{2} \int_{\Sigma} d^2\xi \, y_\mu (\partial_+ v_-^\mu - \partial_- v_+^\mu)\, .
\end{equation}
Fixing the local bosonic shift gauge $x^\mu = \mathrm{const}$ (so $D_\pm x^\mu = v_\pm^\mu$), the gauge-fixed action reads
\begin{align}\label{eq:Saux_bos_1st}
S_{aux}^b = \int_{\Sigma} d^2\xi \Big[ & \kappa v_+^\mu \Pi_{+\mu\nu} v_-^\nu - \pi_\alpha \left( \partial_- \theta^\alpha + E^\alpha{}_\nu(\bar{\theta}) v_-^\nu \right) + \left( \partial_+ \bar{\theta}^\alpha + v_+^\mu \bar{E}_\mu{}^\alpha(\theta) \right) \bar{\pi}_\alpha \nonumber\\
& + \frac{2}{\kappa} \pi_\alpha f^{\alpha\beta} \bar{\pi}_\beta + \frac{\kappa}{2} y_\mu (\partial_+ v_-^\mu - \partial_- v_+^\mu) \Big]\, .
\end{align}

Varying (\ref{eq:Saux_bos_1st}) with respect to the Lagrange multipliers $y_\mu$ gives $\partial_+ v_-^\mu - \partial_- v_+^\mu = 0 \Rightarrow v_\pm^\mu = \partial_\pm x^\mu$, which restores the starting action (\ref{eq:S_1st_order}). On the other hand, varying (\ref{eq:Saux_bos_1st}) with respect to $v_+^\mu$ and $v_-^\nu$ produces
\begin{align}
\kappa \Pi_{+\mu\nu} v_-^\nu + \bar{E}_\mu{}^\alpha(\theta) \bar{\pi}_\alpha + \frac{\kappa}{2} \partial_- y_\mu &= 0\, , \label{eq:eom_vp_1st}\\[4pt]
\kappa v_+^\mu \Pi_{+\mu\nu} - \pi_\alpha E^\alpha{}_\nu(\bar{\theta}) - \frac{\kappa}{2} \partial_+ y_\nu &= 0\, . \label{eq:eom_vm_1st}
\end{align}
Introducing the inverse tensor $\Theta_\mp^{\mu\nu}$ of $\Pi_{\pm\mu\nu}$ \cite{NOS2022RR,DNO2026Double},
\begin{align}\label{eq:Theta_def}
\Theta_\mp^{\mu\rho} \Pi_{\pm\rho\nu} &= \delta^\mu_\nu\, , \qquad \Pi_{\pm\mu\rho} \Theta_\mp^{\rho\nu} = \delta_\mu^\nu\, , \nonumber\\[2pt]
\Theta_\pm^{\mu\nu} &= -4 (G_E^{-1} \Pi_\pm G^{-1})^{\mu\nu}\, , \qquad
G_{E\mu\nu} \equiv G_{\mu\nu} - 4 (B G^{-1} B)_{\mu\nu}\, ,
\end{align}
where $G_{E\mu\nu}$ is the open-string effective metric, equations (\ref{eq:eom_vp_1st})--(\ref{eq:eom_vm_1st}) yield
\begin{align}
v_-^\mu &= -\frac{1}{2} \Theta_-^{\mu\nu} \partial_- y_\nu - \frac{1}{\kappa} \Theta_-^{\mu\nu} \bar{E}_\nu{}^\alpha(\theta) \bar{\pi}_\alpha\, , \label{eq:sol_vm_1st}\\[4pt]
v_+^\mu &= \frac{1}{2} \partial_+ y_\nu \Theta_-^{\nu\mu} + \frac{1}{\kappa} \pi_\alpha E^\alpha{}_\nu(\bar{\theta}) \Theta_-^{\nu\mu}\, . \label{eq:sol_vp_1st}
\end{align}
Combining (\ref{eq:sol_vm_1st})--(\ref{eq:sol_vp_1st}) with $v_\pm^\mu = \partial_\pm x^\mu$ furnishes the first-order bosonic T-dual transformation laws:
\begin{align}
\partial_- x^\mu &\cong -\frac{1}{2} \Theta_-^{\mu\nu} \partial_- y_\nu - \frac{1}{\kappa} \Theta_-^{\mu\nu} \bar{E}_\nu{}^\alpha(\theta) \bar{\pi}_\alpha\, , \label{eq:tdual_x_m_1st}\\[4pt]
\partial_+ x^\mu &\cong \frac{1}{2} \partial_+ y_\nu \Theta_-^{\nu\mu} + \frac{1}{\kappa} \pi_\alpha E^\alpha{}_\nu(\bar{\theta}) \Theta_-^{\nu\mu}\, . \label{eq:tdual_x_p_1st}
\end{align}
Substituting (\ref{eq:sol_vm_1st})--(\ref{eq:sol_vp_1st}) back into (\ref{eq:Saux_bos_1st}), we obtain the first-order bosonic T-dual action
\begin{align}\label{eq:bS_1st}
{}^b S = \int_{\Sigma} d^2\xi \Big[ & \frac{\kappa}{4} \partial_+ y_\mu \Theta_-^{\mu\nu} \partial_- y_\nu
- \pi_\alpha \left( \partial_- \theta^\alpha - \frac{1}{2} E^\alpha{}_\rho(\bar{\theta}) \Theta_-^{\rho\mu} \partial_- y_\mu \right) \nonumber\\
& + \left( \partial_+ \bar{\theta}^\alpha + \frac{1}{2} \partial_+ y_\mu \Theta_-^{\mu\nu} \bar{E}_\nu{}^\alpha(\theta) \right) \bar{\pi}_\alpha
+ \frac{2}{\kappa} \pi_\alpha \, {}^b F^{\alpha\beta}(\theta,\bar{\theta}) \, \bar{\pi}_\beta \Big]\, .
\end{align}
Comparing (\ref{eq:bS_1st}) with (\ref{eq:S_1st_order}), we read off the bosonic T-dual background fields in the first-order representation:
\begin{align}
{}^b \Pi_+^{\mu\nu} &= \frac{1}{4} \Theta_-^{\mu\nu}\, , \label{eq:bPi_1st}\\[4pt]
{}^b E^{\alpha\mu}(\bar{\theta}) &= -\frac{1}{2} E^\alpha{}_\rho(\bar{\theta}) \Theta_-^{\rho\mu}\, , \qquad
{}^b \bar{E}^{\mu\alpha}(\theta) = \frac{1}{2} \Theta_-^{\mu\rho} \bar{E}_\rho{}^\alpha(\theta)\, , \label{eq:bE_1st}\\[4pt]
{}^b F^{\alpha\beta}(\theta,\bar{\theta}) &= f^{\alpha\beta} + \frac{1}{2} E^\alpha{}_\mu(\bar{\theta}) \Theta_-^{\mu\nu} \bar{E}_\nu{}^\beta(\theta)\, . \label{eq:bF_1st}
\end{align}
Because $S$ did not depend on $x^\mu$, the bosonic T-dual action ${}^b S$ is {\it local}. However, bosonic T-duality maps the $\theta,\bar{\theta}$-dependence of the Rarita-Schwinger fields into the dual RR bispinor ${}^b F^{\alpha\beta}(\theta,\bar{\theta})$.

\subsection{Elimination of \texorpdfstring{$\pi_\alpha, \bar{\pi}_\alpha$}{pi, bar pi}, Sherman-Morrison-Woodbury identities, and second-order \texorpdfstring{${}^b S$}{bS}}

Let us now eliminate $\pi_\alpha$ and $\bar{\pi}_\alpha$ from (\ref{eq:bS_1st}) and add the BRST gauge-fixing term (\ref{eq:Sgf}). Note that in the general background (\ref{eq:bF_1st}), ${}^b F^{\alpha\beta}(\theta,\bar{\theta})$ is {\it not} antisymmetric under $\alpha \leftrightarrow \beta$ because $\Psi^\alpha{}_\mu$ and $\bar{\Psi}_\nu{}^\beta$ are independent spinors and $\Theta_-^{\mu\nu}$ has both symmetric and antisymmetric parts. Nevertheless, let $\left({}^b F^{-1}(\theta,\bar{\theta})\right)_{\beta\alpha}$ denote the exact matrix inverse of ${}^b F^{\alpha\beta}(\theta,\bar{\theta})$, satisfying
\begin{equation}\label{eq:bF_inv_def}
{}^b F^{\gamma\beta}(\theta,\bar{\theta}) \left({}^b F^{-1}(\theta,\bar{\theta})\right)_{\beta\alpha} = \delta^\gamma_\alpha\, , \qquad
\left({}^b F^{-1}(\theta,\bar{\theta})\right)_{\beta\alpha} {}^b F^{\alpha\gamma}(\theta,\bar{\theta}) = \delta_\beta^\gamma\, .
\end{equation}
Taking the left variation of (\ref{eq:bS_1st}) with respect to $\pi_\alpha$ and the right variation with respect to $\bar{\pi}_\beta$,
\begin{align}
\frac{\delta_L ({}^b S)}{\delta \pi_\alpha} &= -\left( \partial_- \theta^\alpha - \frac{1}{2} E^\alpha{}_\rho(\bar{\theta}) \Theta_-^{\rho\mu} \partial_- y_\mu \right) + \frac{2}{\kappa} {}^b F^{\alpha\beta}(\theta,\bar{\theta}) \bar{\pi}_\beta = 0\, , \label{eq:eom_pi_bS}\\[4pt]
\frac{\delta_R ({}^b S)}{\delta \bar{\pi}_\beta} &= \left( \partial_+ \bar{\theta}^\beta + \frac{1}{2} \partial_+ y_\mu \Theta_-^{\mu\nu} \bar{E}_\nu{}^\beta(\theta) \right) + \frac{2}{\kappa} \pi_\alpha {}^b F^{\alpha\beta}(\theta,\bar{\theta}) = 0\, , \label{eq:eom_pibar_bS}
\end{align}
and multiplying by $\left({}^b F^{-1}(\theta,\bar{\theta})\right)$ using (\ref{eq:bF_inv_def}) (without requiring antisymmetry of ${}^b F$), we find
\begin{align}
\bar{\pi}_\beta &= \frac{\kappa}{2} \left({}^b F^{-1}(\theta,\bar{\theta})\right)_{\beta\alpha} \left( \partial_- \theta^\alpha - \frac{1}{2} E^\alpha{}_\rho(\bar{\theta}) \Theta_-^{\rho\mu} \partial_- y_\mu \right)\, , \label{eq:sol_pibar_bS}\\[4pt]
\pi_\alpha &= -\frac{\kappa}{2} \left( \partial_+ \bar{\theta}^\beta + \frac{1}{2} \partial_+ y_\mu \Theta_-^{\mu\nu} \bar{E}_\nu{}^\beta(\theta) \right) \left({}^b F^{-1}(\theta,\bar{\theta})\right)_{\beta\alpha}\, . \label{eq:sol_pi_bS}
\end{align}
Substituting (\ref{eq:sol_pibar_bS})--(\ref{eq:sol_pi_bS}) into (\ref{eq:bS_1st}), relabeling $\beta \leftrightarrow \alpha$, and adding the BRST gauge-fixing action $S_{gf}$ from (\ref{eq:Sgf}) gives the gauge-fixed second-order bosonic T-dual action
\begin{align}\label{eq:bS_2nd}
{}^b S_{\mathrm{full}} = \kappa \int_{\Sigma} d^2\xi \Big[ & \frac{1}{4} \partial_+ y_\mu \Theta_-^{\mu\nu} \partial_- y_\nu - \frac{1}{2} \partial_- \bar{\theta}^\alpha (\alpha^{-1})_{\alpha\beta} \partial_+ \theta^\beta \nonumber\\
& + \frac{1}{2} \left( \partial_+ \bar{\theta}^\alpha + \frac{1}{2} \partial_+ y_\mu \Theta_-^{\mu\nu} \bar{E}_\nu{}^\alpha(\theta) \right) \left({}^b F^{-1}(\theta,\bar{\theta})\right)_{\alpha\beta} \nonumber\\
& \quad \times \left( \partial_- \theta^\beta - \frac{1}{2} E^\beta{}_\rho(\bar{\theta}) \Theta_-^{\rho\sigma} \partial_- y_\sigma \right) \Big]\, .
\end{align}

To expand (\ref{eq:bS_2nd}) explicitly in the linear-order approximation in $\theta^\alpha, \bar{\theta}^\alpha$, we decompose ${}^b F^{\alpha\beta}(\theta,\bar{\theta})$ into its constant zeroth-order improved RR tensor $\bar{f}^{\alpha\beta}$ and linear perturbation $\Delta({}^b F)^{\alpha\beta}(\theta,\bar{\theta})$:
\begin{equation}\label{eq:bF_linear}
{}^b F^{\alpha\beta}(\theta,\bar{\theta}) = \bar{f}^{\alpha\beta} + \Delta({}^b F)^{\alpha\beta}(\theta,\bar{\theta}) + \mathcal{O}(\theta\bar{\theta})\, ,
\end{equation}
where
\begin{align}
\bar{f}^{\alpha\beta} &\equiv f^{\alpha\beta} + \frac{1}{2} \Psi^\alpha{}_\mu \Theta_-^{\mu\nu} \bar{\Psi}_\nu{}^\beta\, , \label{eq:fbar_def}\\[4pt]
\Delta({}^b F)^{\alpha\beta}(\theta,\bar{\theta}) &\equiv \frac{1}{2} \Psi^\alpha{}_\mu \Theta_-^{\mu\nu} (\Gamma_\nu \theta)_\gamma f^{\gamma\beta} + \frac{1}{2} f^{\alpha\gamma} (\Gamma_\mu \bar{\theta})_\gamma \Theta_-^{\mu\nu} \bar{\Psi}_\nu{}^\beta\, . \label{eq:Delta_bF}
\end{align}
Expanding the matrix inverse to first order around $(\bar{f}^{-1})_{\alpha\beta}$ via $(\bar{f} + \Delta({}^b F))^{-1} = \bar{f}^{-1} - \bar{f}^{-1}\Delta({}^b F)\bar{f}^{-1} + \dots$ yields
\begin{align}\label{eq:bFinv_linear}
\left({}^b F^{-1}(\theta,\bar{\theta})\right)_{\alpha\beta} = (\bar{f}^{-1})_{\alpha\beta}
&- \frac{1}{2} (\bar{f}^{-1})_{\alpha\delta} \Psi^\delta{}_\mu \Theta_-^{\mu\nu} (\Gamma_\nu \theta)_\gamma f^{\gamma\sigma} (\bar{f}^{-1})_{\sigma\beta} \nonumber\\
&- \frac{1}{2} (\bar{f}^{-1})_{\alpha\delta} f^{\delta\gamma} (\Gamma_\mu \bar{\theta})_\gamma \Theta_-^{\mu\nu} \bar{\Psi}_\nu{}^\sigma (\bar{f}^{-1})_{\sigma\beta}\, .
\end{align}

A central algebraic tool for simplifying (\ref{eq:bS_2nd}) and proving commutativity of T-dualities in the general unconstrained background is the set of Grassmann Sherman-Morrison-Woodbury identities connecting $\Pi_{+\mu\nu}$, $\breve{\Pi}_{+\mu\nu}$ in (\ref{eq:Pibreve_def}) with inverse $\breve{\Theta}_-^{\mu\nu}$ ($\breve{\Theta}_-^{\mu\rho}\breve{\Pi}_{+\rho\nu} = \delta^\mu_\nu$), $f^{\alpha\beta}$, and $\bar{f}^{\alpha\beta}$ in (\ref{eq:fbar_def}) with inverse $(\bar{f}^{-1})_{\alpha\beta}$ (cf.\ Refs.~\cite{NOS2022RR,NO2022Combined}). Because matrix multiplication preserves the left-to-right ordering of the Grassmann-odd matrices $\Psi$ and $\bar{\Psi}$, no Grassmann transposition signs arise, and direct multiplication establishes the four exact identities:
\begin{align}
(\bar{f}^{-1})_{\alpha\beta} &= (f^{-1})_{\alpha\beta} - \frac{1}{2} (f^{-1})_{\alpha\gamma} \Psi^\gamma{}_\mu \breve{\Theta}_-^{\mu\nu} \bar{\Psi}_\nu{}^\delta (f^{-1})_{\delta\beta}\, , \label{eq:SMW1}\\[4pt]
\breve{\Theta}_-^{\mu\nu} &= \Theta_-^{\mu\nu} - \frac{1}{2} \Theta_-^{\mu\rho} \bar{\Psi}_\rho{}^\alpha (\bar{f}^{-1})_{\alpha\beta} \Psi^\beta{}_\sigma \Theta_-^{\sigma\nu}\, , \label{eq:SMW2}\\[4pt]
\Theta_-^{\mu\rho} \bar{\Psi}_\rho{}^\alpha (\bar{f}^{-1})_{\alpha\beta} &= \breve{\Theta}_-^{\mu\rho} \bar{\Psi}_\rho{}^\alpha (f^{-1})_{\alpha\beta}\, , \label{eq:SMW3}\\[4pt]
(\bar{f}^{-1})_{\alpha\beta} \Psi^\beta{}_\rho \Theta_-^{\rho\nu} &= (f^{-1})_{\alpha\beta} \Psi^\beta{}_\rho \breve{\Theta}_-^{\rho\nu}\, . \label{eq:SMW4}
\end{align}
By the same token, applying (\ref{eq:SMW2}) to the full $\theta,\bar{\theta}$-dependent matrices $\bar{\Pi}_{+\mu\nu}(\theta,\bar{\theta})$ in (\ref{eq:Pibar_def}) and ${}^b F^{\alpha\beta}(\theta,\bar{\theta})$ in (\ref{eq:bF_1st}) relates the inverse $\bar{\Theta}_-^{\mu\nu}(\theta,\bar{\theta})$ of $\bar{\Pi}_{+\mu\nu}(\theta,\bar{\theta})$ ($\bar{\Theta}_-^{\mu\rho}\bar{\Pi}_{+\rho\nu} = \delta^\mu_\nu$) directly to $({}^b F^{-1})_{\alpha\beta}$:
\begin{align}\label{eq:Thetabar_linear}
\bar{\Theta}_-^{\mu\nu}(\theta,\bar{\theta}) &= \Theta_-^{\mu\nu} - \frac{1}{2} \Theta_-^{\mu\rho} \bar{E}_\rho{}^\alpha(\theta) \left({}^b F^{-1}(\theta,\bar{\theta})\right)_{\alpha\beta} E^\beta{}_\sigma(\bar{\theta}) \Theta_-^{\sigma\nu} \nonumber\\
&= \breve{\Theta}_-^{\mu\nu} - \frac{1}{2} \breve{\Theta}_-^{\mu\rho} \left[ (\Gamma_\rho \theta)_\beta \Psi^\beta{}_\sigma + \bar{\Psi}_\rho{}^\alpha (\Gamma_\sigma \bar{\theta})_\alpha \right] \breve{\Theta}_-^{\sigma\nu} + \mathcal{O}(\theta\bar{\theta})\, .
\end{align}
Expanding (\ref{eq:bS_2nd}) into canonical second-order worldsheet derivative bilinears in $(y_\mu, \theta^\alpha, \bar{\theta}^\alpha)$ and comparing with (\ref{eq:S_2nd_expanded}), the second-order bosonic T-dual background fields are:
\begin{align}
{}^b \bar{\Pi}_+^{\mu\nu}(\theta,\bar{\theta}) &= {}^b \Pi_+^{\mu\nu} + \frac{1}{2} {}^b \bar{E}^{\mu\alpha}(\theta) \left({}^b F^{-1}(\theta,\bar{\theta})\right)_{\alpha\beta} {}^b E^{\beta\nu}(\bar{\theta}) = \frac{1}{4} \bar{\Theta}_-^{\mu\nu}(\theta,\bar{\theta})\, , \label{eq:bPibar_2nd}\\[4pt]
{}^b \Pi_+^{\mu\nu} &= \frac{1}{4} \Theta_-^{\mu\nu}\, , \qquad
\left({}^b \alpha^{-1}\right)_{\alpha\beta} = (\alpha^{-1})_{\alpha\beta}\, , \label{eq:bPi_2nd}\\[4pt]
{}^b \bar{E}^{\mu\alpha}(\theta) &= \frac{1}{2} \Theta_-^{\mu\rho} \bar{E}_\rho{}^\alpha(\theta)\, , \qquad
{}^b E^{\beta\nu}(\bar{\theta}) = -\frac{1}{2} E^\beta{}_\rho(\bar{\theta}) \Theta_-^{\rho\nu}\, , \label{eq:bE_2nd}
\end{align}
together with $\left({}^b F^{-1}(\theta,\bar{\theta})\right)_{\alpha\beta}$ given in (\ref{eq:bFinv_linear}). Notably, writing (\ref{eq:eom_vp_1st})--(\ref{eq:eom_vm_1st}) on the second-order momenta (\ref{eq:sol_pibar_S})--(\ref{eq:sol_pi_S}) also gives the second-order bosonic T-dual transformation laws
\begin{align}
\partial_- y_\mu &\cong -2 \bar{\Pi}_{+\mu\nu}(\theta,\bar{\theta}) \partial_- x^\nu - \bar{E}_\mu{}^\alpha(\theta) (f^{-1})_{\alpha\beta} \partial_- \theta^\beta\, , \label{eq:tdual_y_m_2nd}\\[4pt]
\partial_+ y_\mu &\cong 2 \partial_+ x^\nu \bar{\Pi}_{+\nu\mu}(\theta,\bar{\theta}) + \partial_+ \bar{\theta}^\alpha (f^{-1})_{\alpha\beta} E^\beta{}_\mu(\bar{\theta})\, , \label{eq:tdual_y_p_2nd}
\end{align}
whose inverse relations to linear order read
\begin{align}
\partial_- x^\mu &\cong -\frac{1}{2} \bar{\Theta}_-^{\mu\nu}(\theta,\bar{\theta}) \left[ \partial_- y_\nu + \bar{E}_\nu{}^\alpha(\theta) (f^{-1})_{\alpha\beta} \partial_- \theta^\beta \right]\, , \label{eq:inv_x_m_2nd}\\[4pt]
\partial_+ x^\mu &\cong \frac{1}{2} \left[ \partial_+ y_\nu - \partial_+ \bar{\theta}^\alpha (f^{-1})_{\alpha\beta} E^\beta{}_\nu(\bar{\theta}) \right] \bar{\Theta}_-^{\nu\mu}(\theta,\bar{\theta})\, . \label{eq:inv_x_p_2nd}
\end{align}

\subsection{Generalized Buscher fermionic T-dualization (\texorpdfstring{${}^b S \to {}^{bf} S$}{bS -> bfS})}

We now perform fermionic T-dualization of the gauge-fixed action (\ref{eq:bS_2nd}) along $\theta^\alpha$ and $\bar{\theta}^\alpha$ via the five-step generalized Buscher procedure \cite{DS2014Weakly,DNS2015Diagram,DS2015Absence,NOS2022RR,ON2022GeneralRR,NO2022Combined}:
\begin{enumerate}
\item {\it Localization of worldsheet derivatives}: Replace fermionic partial derivatives with covariant derivatives containing Grassmann-odd worldsheet gauge fields $u_\pm^\alpha$ and $\bar{u}_\pm^\alpha$,
\begin{equation}\label{eq:D_ferm}
\partial_\pm \theta^\alpha \to D_\pm \theta^\alpha = \partial_\pm \theta^\alpha + u_\pm^\alpha\, , \qquad
\partial_\pm \bar{\theta}^\alpha \to D_\pm \bar{\theta}^\alpha = \partial_\pm \bar{\theta}^\alpha + \bar{u}_\pm^\alpha\, .
\end{equation}
\item {\it Invariant fermionic coordinates}: Because the background fields in (\ref{eq:bS_2nd}) depend explicitly on $\theta^\alpha$ and $\bar{\theta}^\alpha$, replace undifferentiated coordinates inside ${}^b \bar{E}^{\mu\alpha}(\theta)$, ${}^b E^{\beta\nu}(\bar{\theta})$, and $\left({}^b F^{-1}(\theta,\bar{\theta})\right)_{\alpha\beta}$ by line integrals of covariant derivatives along a path $P$ from a reference worldsheet point $\xi_0$ to $\xi$:
\begin{align}
\theta^\alpha_{\mathrm{inv}} &= \int_P d\xi^m D_m \theta^\alpha = \Delta \theta^\alpha + \Delta U^\alpha\, , &
\Delta U^\alpha &\equiv \int_P d\xi^m u_m^\alpha = \int_P \left( d\xi^+ u_+^\alpha + d\xi^- u_-^\alpha \right)\, , \label{eq:theta_inv}\\[4pt]
\bar{\theta}^\alpha_{\mathrm{inv}} &= \int_P d\xi^m D_m \bar{\theta}^\alpha = \Delta \bar{\theta}^\alpha + \Delta \bar{U}^\alpha\, , &
\Delta \bar{U}^\alpha &\equiv \int_P d\xi^m \bar{u}_m^\alpha = \int_P \left( d\xi^+ \bar{u}_+^\alpha + d\xi^- \bar{u}_-^\alpha \right)\, , \label{eq:thetabar_inv}
\end{align}
where $\Delta \theta^\alpha = \theta^\alpha(\xi) - \theta^\alpha(\xi_0)$ and $\Delta \bar{\theta}^\alpha = \bar{\theta}^\alpha(\xi) - \bar{\theta}^\alpha(\xi_0)$, with $\theta^\alpha(\xi_0) = \bar{\theta}^\alpha(\xi_0) = 0$.
\item {\it Lagrange multipliers}: Add the auxiliary term enforcing vanishing field strengths of $u_\pm^\alpha$ and $\bar{u}_\pm^\alpha$ with Grassmann-odd dual coordinates $\bar{z}_\alpha, z_\alpha$,
\begin{equation}\label{eq:Sadd_ferm}
S_{add}^f = \frac{\kappa}{2} \int_{\Sigma} d^2\xi \left[ \bar{z}_\alpha (\partial_+ u_-^\alpha - \partial_- u_+^\alpha) + (\partial_+ \bar{u}_-^\alpha - \partial_- \bar{u}_+^\alpha) z_\alpha \right]\, .
\end{equation}
\item {\it Gauge fixing}: Fix the local fermionic shift gauge $\theta^\alpha(\xi) = \theta^\alpha(\xi_0) = 0$, $\bar{\theta}^\alpha(\xi) = \bar{\theta}^\alpha(\xi_0) = 0$, so that
\begin{equation}\label{eq:ferm_gf_subs}
D_\pm \theta^\alpha \to u_\pm^\alpha\, , \qquad D_\pm \bar{\theta}^\alpha \to \bar{u}_\pm^\alpha\, , \qquad
\theta^\alpha_{\mathrm{inv}} \to \Delta U^\alpha\, , \qquad \bar{\theta}^\alpha_{\mathrm{inv}} \to \Delta \bar{U}^\alpha\, .
\end{equation}
\end{enumerate}

Implementing these four steps in (\ref{eq:bS_2nd}) yields the gauge-fixed auxiliary action \cite{DS2015Absence}
\begin{align}\label{eq:bS_aux}
{}^b S_{aux} = \kappa \int_{\Sigma} d^2\xi \Big[ & \frac{1}{4} \partial_+ y_\mu \Theta_-^{\mu\nu} \partial_- y_\nu - \frac{1}{2} \bar{u}_-^\alpha (\alpha^{-1})_{\alpha\beta} u_+^\beta \nonumber\\
& + \frac{1}{2} \left( \bar{u}_+^\alpha + \frac{1}{2} \partial_+ y_\mu \Theta_-^{\mu\nu} \bar{E}_\nu{}^\alpha(\Delta U) \right) \left({}^b F^{-1}(\Delta U, \Delta \bar{U})\right)_{\alpha\beta} \nonumber\\
& \quad \times \left( u_-^\beta - \frac{1}{2} E^\beta{}_\rho(\Delta \bar{U}) \Theta_-^{\rho\sigma} \partial_- y_\sigma \right) \nonumber\\
& + \frac{1}{2} \bar{z}_\alpha (\partial_+ u_-^\alpha - \partial_- u_+^\alpha) + \frac{1}{2} (\partial_+ \bar{u}_-^\alpha - \partial_- \bar{u}_+^\alpha) z_\alpha \Big]\, .
\end{align}
Varying (\ref{eq:bS_aux}) with respect to $\bar{z}_\alpha$ and $z_\alpha$ gives $\partial_+ u_-^\alpha - \partial_- u_+^\alpha = 0 \Rightarrow u_\pm^\alpha = \partial_\pm \theta^\alpha$ ($\Delta U^\alpha = \theta^\alpha$) and $\partial_+ \bar{u}_-^\alpha - \partial_- \bar{u}_+^\alpha = 0 \Rightarrow \bar{u}_\pm^\alpha = \partial_\pm \bar{\theta}^\alpha$ ($\Delta \bar{U}^\alpha = \bar{\theta}^\alpha$), recovering (\ref{eq:bS_2nd}) identically.

For Step~5 (eliminating the gauge fields $u_\pm^\alpha, \bar{u}_\pm^\alpha$), let us decompose ${}^b S_{aux} = {}^b S_{aux}^{(0)} + {}^b S_{aux}^{(1)}$ into its zeroth-order part and its linear-in-$(\Delta U, \Delta \bar{U})$ part. Using the Sherman-Morrison-Woodbury identities (\ref{eq:SMW1})--(\ref{eq:SMW4}) together with $f \bar{f}^{-1} = I - \frac{1}{2}\Psi \Theta_- \bar{\Psi} \bar{f}^{-1}$ and $\bar{f}^{-1} f = I - \frac{1}{2}\bar{f}^{-1}\Psi \Theta_- \bar{\Psi}$, all three sources of $(\Delta U, \Delta \bar{U})$-dependence in (\ref{eq:bS_aux})---namely $\bar{E}_\nu{}^\alpha(\Delta U)$, $E^\beta{}_\rho(\Delta \bar{U})$, and $\left({}^b F^{-1}(\Delta U, \Delta \bar{U})\right)_{\alpha\beta}$ in (\ref{eq:bFinv_linear})---combine remarkably into
\begin{equation}\label{eq:bS_aux_1}
{}^b S_{aux}^{(1)} = \frac{\kappa}{2} \int_{\Sigma} d^2\xi \left[ V_+^\mu (\Gamma_\mu \Delta U)_\beta \left( u_-^\beta + \Psi^\beta{}_\nu V_-^\nu \right) + \left( \bar{u}_+^\alpha + V_+^\mu \bar{\Psi}_\mu{}^\alpha \right) (\Gamma_\nu \Delta \bar{U})_\alpha V_-^\nu \right]\, ,
\end{equation}
where we defined the composite bosonic currents
\begin{align}\label{eq:Vpm_def}
V_+^\mu(y,\bar{u}_+) &\equiv \frac{1}{2} \left( \partial_+ y_\rho - \bar{u}_+^\alpha (f^{-1})_{\alpha\delta} \Psi^\delta{}_\rho \right) \breve{\Theta}_-^{\rho\mu}\, , \nonumber\\[3pt]
V_-^\nu(y,u_-) &\equiv -\frac{1}{2} \breve{\Theta}_-^{\nu\sigma} \left( \partial_- y_\sigma + \bar{\Psi}_\sigma{}^\alpha (f^{-1})_{\alpha\delta} u_-^\delta \right)\, .
\end{align}

Varying ${}^b S_{aux}^{(0)}$ first gives the zeroth-order gauge-field solutions:
\begin{align}
u_+^{(0)\alpha} &= -\alpha^{\alpha\beta} \partial_+ z_\beta\, , &
\bar{u}_-^{(0)\alpha} &= \partial_- \bar{z}_\beta \alpha^{\beta\alpha}\, , \label{eq:u_bf0_alpha}\\[4pt]
u_-^{(0)\alpha} &= \frac{1}{2} \Psi^\alpha{}_\rho \Theta_-^{\rho\nu} \partial_- y_\nu - \bar{f}^{\alpha\beta} \partial_- z_\beta\, , &
\bar{u}_+^{(0)\alpha} &= \partial_+ \bar{z}_\beta \bar{f}^{\beta\alpha} - \frac{1}{2} \partial_+ y_\mu \Theta_-^{\mu\nu} \bar{\Psi}_\nu{}^\alpha\, . \label{eq:u_bf0_fbar}
\end{align}
Therefore, the zeroth-order non-local fermionic arguments $\Delta U^{(0)\alpha} = \int_P d\xi^m u_m^{(0)\alpha}$ and $\Delta \bar{U}^{(0)\alpha} = \int_P d\xi^m \bar{u}_m^{(0)\alpha}$ take the explicit form
\begin{align}
\Delta U^{(0)\alpha} &= -\int_P d\xi^+ \, \alpha^{\alpha\beta} \partial_+ z_\beta + \int_P d\xi^- \left( \frac{1}{2} \Psi^\alpha{}_\rho \Theta_-^{\rho\nu} \partial_- y_\nu - \bar{f}^{\alpha\beta} \partial_- z_\beta \right)\, , \label{eq:DeltaU0_bf}\\[4pt]
\Delta \bar{U}^{(0)\alpha} &= \int_P d\xi^+ \left( \partial_+ \bar{z}_\beta \bar{f}^{\beta\alpha} - \frac{1}{2} \partial_+ y_\mu \Theta_-^{\mu\nu} \bar{\Psi}_\nu{}^\alpha \right) + \int_P d\xi^- \, \partial_- \bar{z}_\beta \alpha^{\beta\alpha}\, . \label{eq:DeltaUbar0_bf}
\end{align}
Moreover, substituting (\ref{eq:u_bf0_fbar}) into (\ref{eq:Vpm_def}) and applying $\breve{\Pi}_+ \breve{\Theta}_- = I$ cancels $\breve{\Theta}_-$ in favor of $\Theta_-$, showing that $V_\pm^{(0)\mu} = \partial_\pm \Delta V^{(0)\mu}$ with the zeroth-order bosonic line integral (cf.\ Ref.~\cite{DNO2026Double})
\begin{equation}\label{eq:DeltaV0_def}
\Delta V^{(0)\mu} = \frac{1}{2} \int_P d\xi^+ \left( \partial_+ y_\rho - \partial_+ \bar{z}_\alpha \Psi^\alpha{}_\rho \right) \Theta_-^{\rho\mu}
- \frac{1}{2} \int_P d\xi^- \, \Theta_-^{\mu\sigma} \left( \partial_- y_\sigma - \bar{\Psi}_\sigma{}^\alpha \partial_- z_\alpha \right)\, ,
\end{equation}
while $u_-^{(0)\beta} + \Psi^\beta{}_\nu V_-^{(0)\nu} = -f^{\beta\gamma} \partial_- z_\gamma$ and $\bar{u}_+^{(0)\alpha} + V_+^{(0)\mu} \bar{\Psi}_\mu{}^\alpha = \partial_+ \bar{z}_\gamma f^{\gamma\alpha}$.

Now we include the linear-order variations of (\ref{eq:bS_aux}), consisting of both the explicit variations with respect to $u_\pm^\alpha, \bar{u}_\pm^\alpha$ (at fixed $\Delta U, \Delta \bar{U}$) and the implicit variations through $\Delta U^\gamma, \Delta \bar{U}^\gamma$ in (\ref{eq:bS_aux_1}). As derived in detail in Appendix~A using the worldsheet antisymmetrization and partial integration prescription of Ref.~\cite{NOS2022RR} ($\partial_+ A \, \Phi \, \partial_- B \to \epsilon^{mn} \partial_m A \, \Phi \, \partial_n B$ with $\epsilon^{10} = -\epsilon^{01} = 1$, i.e.\ $\epsilon^{+-} = -\epsilon^{-+} = \frac{1}{2}$ in light-cone indices), the full equations of motion for $u_+^\beta, \bar{u}_-^\alpha, \bar{u}_+^\alpha, u_-^\beta$ read
\begin{align}
-\frac{1}{2} \bar{u}_-^\alpha (\alpha^{-1})_{\alpha\beta} + \frac{1}{2} \partial_- \bar{z}_\beta + \beta_{+\beta}^{bf} &= 0\, , \label{eq:eom_up_bf}\\[4pt]
-\frac{1}{2} (\alpha^{-1})_{\alpha\beta} u_+^\beta - \frac{1}{2} \partial_+ z_\alpha + \bar{\beta}_{-\alpha}^{bf} &= 0\, , \label{eq:eom_ubarm_bf}\\[4pt]
\frac{1}{2} \left({}^b F^{-1}(\Delta U, \Delta \bar{U})\right)_{\alpha\beta} \left( u_-^\beta - \frac{1}{2} E^\beta{}_\rho(\Delta \bar{U}) \Theta_-^{\rho\nu} \partial_- y_\nu \right) + \frac{1}{2} \partial_- z_\alpha + \bar{\beta}_{+\alpha}^{bf} &= 0\, , \label{eq:eom_ubarp_bf}\\[4pt]
\frac{1}{2} \left( \bar{u}_+^\alpha + \frac{1}{2} \partial_+ y_\mu \Theta_-^{\mu\nu} \bar{E}_\nu{}^\alpha(\Delta U) \right) \left({}^b F^{-1}(\Delta U, \Delta \bar{U})\right)_{\alpha\beta} - \frac{1}{2} \partial_+ \bar{z}_\beta + \beta_{-\beta}^{bf} &= 0\, , \label{eq:eom_um_bf}
\end{align}
where the local fermionic $\beta$-functions are given in terms of $\Delta V^{(0)\mu}$, $\Theta^{(0)\beta} \equiv \Delta U^{(0)\beta} + \Psi^\beta{}_\rho \Delta V^{(0)\rho}$, and $\bar{\Theta}^{(0)\beta} \equiv \Delta \bar{U}^{(0)\beta} + \Delta V^{(0)\rho} \bar{\Psi}_\rho{}^\beta$ by
\begin{align}
\beta_{+\alpha}^{bf} &= \frac{1}{8} (\Gamma_\mu)_{\alpha\beta} \left[ \Delta V^{(0)\mu} \partial_- \Theta^{(0)\beta} - (\partial_- \Delta V^{(0)\mu}) \Theta^{(0)\beta} \right]\, , \label{eq:betap_bf}\\[4pt]
\beta_{-\alpha}^{bf} &= \frac{1}{8} (\Gamma_\mu)_{\alpha\beta} \left[ (\partial_+ \Delta V^{(0)\mu}) \Theta^{(0)\beta} - \Delta V^{(0)\mu} \partial_+ \Theta^{(0)\beta} \right]\, , \label{eq:betam_bf}\\[4pt]
\bar{\beta}_{+\alpha}^{bf} &= \frac{1}{8} (\Gamma_\nu)_{\alpha\beta} \left[ \bar{\Theta}^{(0)\beta} (\partial_- \Delta V^{(0)\nu}) - (\partial_- \bar{\Theta}^{(0)\beta}) \Delta V^{(0)\nu} \right]\, , \label{eq:betabarp_bf}\\[4pt]
\bar{\beta}_{-\alpha}^{bf} &= \frac{1}{8} (\Gamma_\nu)_{\alpha\beta} \left[ (\partial_+ \bar{\Theta}^{(0)\beta}) \Delta V^{(0)\nu} - \bar{\Theta}^{(0)\beta} (\partial_+ \Delta V^{(0)\nu}) \right]\, . \label{eq:betabarm_bf}
\end{align}
Solving (\ref{eq:eom_up_bf})--(\ref{eq:eom_um_bf}) iteratively to first order in the coordinate-dependent perturbations yields
\begin{align}
u_+^\alpha &= -\alpha^{\alpha\beta} \left( \partial_+ z_\beta - 2 \bar{\beta}_{-\beta}^{bf} \right)\, , \label{eq:sol_up_bf}\\[4pt]
\bar{u}_-^\alpha &= \left( \partial_- \bar{z}_\beta + 2 \beta_{+\beta}^{bf} \right) \alpha^{\beta\alpha}\, , \label{eq:sol_ubarm_bf}\\[4pt]
u_-^\alpha &= \frac{1}{2} E^\alpha{}_\rho(\Delta \bar{U}^{(0)}) \Theta_-^{\rho\nu} \partial_- y_\nu - {}^b F^{\alpha\beta}(\Delta U^{(0)}, \Delta \bar{U}^{(0)}) \partial_- z_\beta - 2 \bar{f}^{\alpha\beta} \bar{\beta}_{+\beta}^{bf}\, , \label{eq:sol_um_bf}\\[4pt]
\bar{u}_+^\alpha &= \partial_+ \bar{z}_\beta \, {}^b F^{\beta\alpha}(\Delta U^{(0)}, \Delta \bar{U}^{(0)}) - \frac{1}{2} \partial_+ y_\mu \Theta_-^{\mu\nu} \bar{E}_\nu{}^\alpha(\Delta U^{(0)}) - 2 \beta_{-\beta}^{bf} \bar{f}^{\beta\alpha}\, . \label{eq:sol_ubarp_bf}
\end{align}

Inserting (\ref{eq:sol_up_bf})--(\ref{eq:sol_ubarp_bf}) back into (\ref{eq:bS_aux}) and keeping terms up to linear order in $\Delta U^{(0)}, \Delta \bar{U}^{(0)}$, all first-order gauge-field shifts proportional to $\beta_{\pm\alpha}^{bf}, \bar{\beta}_{\pm\alpha}^{bf}$ cancel out identically by Euler-Lagrange stationarity of ${}^b S_{aux}^{(0)}$ at $(u^{(0)}, \bar{u}^{(0)})$, while evaluating ${}^b S_{aux}^{(0)} + {}^b S_{aux}^{(1)}$ at $(u^{(0)}, \bar{u}^{(0)})$ produces the fully T-dualized action:
\begin{align}\label{eq:bfS_final}
{}^{bf} S = \kappa \int_{\Sigma} d^2\xi \Big[ & \frac{1}{4} \partial_+ y_\mu \Theta_-^{\mu\nu} \partial_- y_\nu - \frac{1}{2} \partial_- \bar{z}_\alpha \alpha^{\alpha\beta} \partial_+ z_\beta \nonumber\\
& - \frac{1}{4} \partial_+ y_\mu \Theta_-^{\mu\nu} \bar{E}_\nu{}^\beta(\Delta U^{(0)}) \partial_- z_\beta
- \frac{1}{4} \partial_+ \bar{z}_\alpha E^\alpha{}_\mu(\Delta \bar{U}^{(0)}) \Theta_-^{\mu\nu} \partial_- y_\nu \nonumber\\
& + \frac{1}{2} \partial_+ \bar{z}_\alpha \, {}^b F^{\alpha\beta}(\Delta U^{(0)}, \Delta \bar{U}^{(0)}) \, \partial_- z_\beta \Big]\, ,
\end{align}
where $\bar{E}_\nu{}^\beta(\Delta U^{(0)}) = \bar{\Psi}_\nu{}^\beta + (\Gamma_\nu \Delta U^{(0)})_\gamma f^{\gamma\beta}$, $E^\alpha{}_\mu(\Delta \bar{U}^{(0)}) = \Psi^\alpha{}_\mu + (\Gamma_\mu \Delta \bar{U}^{(0)})_\gamma f^{\alpha\gamma}$, and
\begin{equation}\label{eq:bF_DeltaU}
{}^b F^{\alpha\beta}(\Delta U^{(0)}, \Delta \bar{U}^{(0)}) = \bar{f}^{\alpha\beta} + \frac{1}{2} \Psi^\alpha{}_\mu \Theta_-^{\mu\nu} (\Gamma_\nu \Delta U^{(0)})_\gamma f^{\gamma\beta} + \frac{1}{2} f^{\alpha\gamma} (\Gamma_\mu \Delta \bar{U}^{(0)})_\gamma \Theta_-^{\mu\nu} \bar{\Psi}_\nu{}^\beta\, .
\end{equation}

Comparing (\ref{eq:bfS_final}) with the canonical second-order action form (\ref{eq:S_2nd_expanded})--(\ref{eq:S_full}) under $(x^\mu, \theta^\alpha, \bar{\theta}^\alpha) \to (y_\mu, z_\alpha, \bar{z}_\alpha)$, we extract the complete set of T-dual background fields of ${}^{bf} S$:
\begin{align}
{}^{bf} \bar{\Pi}_+^{\mu\nu} &= \frac{1}{4} \Theta_-^{\mu\nu}\, , \label{eq:bf_Pibar}\\[4pt]
\left({}^{bf} F^{-1}(\Delta U^{(0)}, \Delta \bar{U}^{(0)})\right)^{\alpha\beta} &= {}^b F^{\alpha\beta}(\Delta U^{(0)}, \Delta \bar{U}^{(0)})\, , \nonumber\\[2pt]
\left({}^{bf} F(\Delta U^{(0)}, \Delta \bar{U}^{(0)})\right)_{\alpha\beta} &= \left({}^b F^{-1}(\Delta U^{(0)}, \Delta \bar{U}^{(0)})\right)_{\alpha\beta}\, , \label{eq:bf_F}\\[4pt]
{}^{bf} \bar{E}^\mu{}_\alpha(\Delta U^{(0)}, \Delta \bar{U}^{(0)}) &= -\frac{1}{2} \Theta_-^{\mu\nu} \bar{E}_\nu{}^\beta(\Delta U^{(0)}) \left({}^b F^{-1}(\Delta U^{(0)}, \Delta \bar{U}^{(0)})\right)_{\beta\alpha} \nonumber\\
&= -\frac{1}{2} \bar{\Theta}_-^{\mu\nu}(\Delta U^{(0)}, \Delta \bar{U}^{(0)}) \bar{E}_\nu{}^\beta(\Delta U^{(0)}) (f^{-1})_{\beta\alpha}\, , \label{eq:bf_Ebar}\\[4pt]
{}^{bf} E_\alpha{}^\nu(\Delta U^{(0)}, \Delta \bar{U}^{(0)}) &= -\frac{1}{2} \left({}^b F^{-1}(\Delta U^{(0)}, \Delta \bar{U}^{(0)})\right)_{\alpha\beta} E^\beta{}_\mu(\Delta \bar{U}^{(0)}) \Theta_-^{\mu\nu} \nonumber\\
&= -\frac{1}{2} (f^{-1})_{\alpha\beta} E^\beta{}_\mu(\Delta \bar{U}^{(0)}) \bar{\Theta}_-^{\mu\nu}(\Delta U^{(0)}, \Delta \bar{U}^{(0)})\, , \label{eq:bf_E}\\[4pt]
{}^{bf} \Pi_+^{\mu\nu}(\Delta U^{(0)}, \Delta \bar{U}^{(0)}) &= {}^{bf} \bar{\Pi}_+^{\mu\nu} - \frac{1}{2} {}^{bf} \bar{E}^\mu{}_\alpha \left({}^{bf} F^{-1}\right)^{\alpha\beta} {}^{bf} E_\beta{}^\nu
= \frac{1}{4} \bar{\Theta}_-^{\mu\nu}(\Delta U^{(0)}, \Delta \bar{U}^{(0)})\, , \label{eq:bf_Pi}\\[4pt]
\left({}^{bf} \alpha^{-1}\right)^{\alpha\beta} &= \alpha^{\alpha\beta}\, , \qquad \left({}^{bf} \alpha\right)_{\alpha\beta} = (\alpha^{-1})_{\alpha\beta}\, , \label{eq:bf_alpha}
\end{align}
where the second lines of (\ref{eq:bf_Ebar})--(\ref{eq:bf_E}) and (\ref{eq:bf_Pi}) follow directly from the Woodbury push-through and inverse identities (\ref{eq:SMW2})--(\ref{eq:Thetabar_linear}). Notice that while the improved bosonic coupling ${}^{bf}\bar{\Pi}_+^{\mu\nu} = \frac{1}{4}\Theta_-^{\mu\nu}$ in (\ref{eq:bfS_final}) is strictly constant, the un-improved dual tensor ${}^{bf}\Pi_+^{\mu\nu} = \frac{1}{4}\bar{\Theta}_-^{\mu\nu}(\Delta U^{(0)}, \Delta \bar{U}^{(0)})$ acquires non-local coordinate dependence whenever $(\Gamma_\rho \Delta U^{(0)})_\beta \Psi^\beta{}_\sigma + \bar{\Psi}_\rho{}^\alpha (\Gamma_\sigma \Delta \bar{U}^{(0)})_\alpha \neq 0$.

\section{Path 2: Fermionic then bosonic T-dualization (\texorpdfstring{$S \to {}^f S \to {}^{fb} S$}{S -> fS -> fbS}) and commutativity proof}

To establish whether bosonic and fermionic T-dualities commute in the general unconstrained background, we now reverse the order of operations: starting from the gauge-fixed second-order action (\ref{eq:S_full}), we first dualize along the fermionic coordinates $\theta^\alpha, \bar{\theta}^\alpha$ to obtain ${}^f S$, and subsequently dualize ${}^f S$ along the bosonic coordinates $x^\mu$ to obtain ${}^{fb} S$.

\subsection{Fermionic T-dualization of the initial action (\texorpdfstring{$S \to {}^f S$}{S -> fS})}

Applying the five-step generalized Buscher fermionic T-dualization (\ref{eq:D_ferm})--(\ref{eq:ferm_gf_subs}) directly to (\ref{eq:S_full}), we obtain the gauge-fixed auxiliary action
\begin{align}\label{eq:Saux_f}
S_{aux}^f = \kappa \int_{\Sigma} d^2\xi \Big[ & \Pi_{+\mu\nu} \partial_+ x^\mu \partial_- x^\nu - \frac{1}{2} \bar{u}_-^\alpha (\alpha^{-1})_{\alpha\beta} u_+^\beta \nonumber\\
& + \frac{1}{2} \left( \bar{u}_+^\alpha + \partial_+ x^\mu \bar{E}_\mu{}^\alpha(\Delta U) \right) (f^{-1})_{\alpha\beta} \left( u_-^\beta + E^\beta{}_\nu(\Delta \bar{U}) \partial_- x^\nu \right) \nonumber\\
& + \frac{1}{2} \bar{z}_\alpha (\partial_+ u_-^\alpha - \partial_- u_+^\alpha) + \frac{1}{2} (\partial_+ \bar{u}_-^\alpha - \partial_- \bar{u}_+^\alpha) z_\alpha \Big]\, .
\end{align}
On the Lagrange multiplier equations of motion for $\bar{z}_\alpha, z_\alpha$, we have $u_\pm^\alpha = \partial_\pm \theta^\alpha$ ($\Delta U^\alpha = \theta^\alpha$) and $\bar{u}_\pm^\alpha = \partial_\pm \bar{\theta}^\alpha$ ($\Delta \bar{U}^\alpha = \bar{\theta}^\alpha$), recovering (\ref{eq:S_full}).

Using (\ref{eq:E_finv_contractions}), the linear-in-$(\Delta U, \Delta \bar{U})$ part of (\ref{eq:Saux_f}) is simply
\begin{equation}\label{eq:Saux_f_1}
S_{aux}^{f,(1)} = \frac{\kappa}{2} \int_{\Sigma} d^2\xi \left[ \partial_+ x^\mu (\Gamma_\mu \Delta U)_\beta \left( u_-^\beta + \Psi^\beta{}_\nu \partial_- x^\nu \right) + \left( \bar{u}_+^\alpha + \partial_+ x^\mu \bar{\Psi}_\mu{}^\alpha \right) (\Gamma_\nu \Delta \bar{U})_\alpha \partial_- x^\nu \right]\, .
\end{equation}
At zeroth order (setting $\Delta U = \Delta \bar{U} = 0$), varying $S_{aux}^{f,(0)}$ with respect to $u_\pm^\alpha, \bar{u}_\pm^\alpha$ yields
\begin{align}
u_+^{(f,0)\alpha} &= -\alpha^{\alpha\beta} \partial_+ z_\beta\, , &
\bar{u}_-^{(f,0)\alpha} &= \partial_- \bar{z}_\beta \alpha^{\beta\alpha}\, , \label{eq:u_f0_alpha}\\[4pt]
u_-^{(f,0)\alpha} &= -\left( f^{\alpha\beta} \partial_- z_\beta + \Psi^\alpha{}_\nu \partial_- x^\nu \right)\, , &
\bar{u}_+^{(f,0)\alpha} &= \partial_+ \bar{z}_\beta f^{\beta\alpha} - \partial_+ x^\mu \bar{\Psi}_\mu{}^\alpha\, . \label{eq:u_f0_f}
\end{align}
Consequently, the zeroth-order non-local arguments $\Delta U_f^{(0)\alpha}(x,z)$ and $\Delta \bar{U}_f^{(0)\alpha}(x,\bar{z})$ in the intermediate theory ${}^f S$ read
\begin{align}
\Delta U_f^{(0)\alpha}(x,z) &= -\int_P d\xi^+ \, \alpha^{\alpha\beta} \partial_+ z_\beta - \int_P d\xi^- \left( f^{\alpha\beta} \partial_- z_\beta + \Psi^\alpha{}_\nu \partial_- x^\nu \right)\, , \label{eq:DeltaU0_f}\\[4pt]
\Delta \bar{U}_f^{(0)\alpha}(x,\bar{z}) &= \int_P d\xi^+ \left( \partial_+ \bar{z}_\beta f^{\beta\alpha} - \partial_+ x^\mu \bar{\Psi}_\mu{}^\alpha \right) + \int_P d\xi^- \, \partial_- \bar{z}_\beta \alpha^{\beta\alpha}\, . \label{eq:DeltaUbar0_f}
\end{align}
Observe a crucial feature of the general unconstrained background: since $(\Gamma_\mu)_{\gamma\alpha}\Psi^\alpha{}_\nu \neq 0$ and $\bar{\Psi}_\mu{}^\alpha (\Gamma_\nu)_{\alpha\gamma} \neq 0$, the chiral bosonic integrals $-\Psi^\alpha{}_\nu \int_P d\xi^- \partial_- x^\nu$ in (\ref{eq:DeltaU0_f}) and $-\int_P d\xi^+ \partial_+ x^\mu \bar{\Psi}_\mu{}^\alpha$ in (\ref{eq:DeltaUbar0_f}) {\it survive} inside $\bar{E}_\mu{}^\beta(\Delta U_f^{(0)})$ and $E^\alpha{}_\nu(\Delta \bar{U}_f^{(0)})$! (By contrast, if one imposed $(\Gamma_\mu)_{\gamma\alpha}\Psi^\alpha{}_\nu = 0$ and $\bar{\Psi}_\mu{}^\alpha (\Gamma_\nu)_{\alpha\gamma} = 0$, all $x^\mu$-dependence would drop out of $\bar{E}_\mu{}^\beta(\Delta U_f^{(0)})$ and $E^\alpha{}_\nu(\Delta \bar{U}_f^{(0)})$.)

Including the implicit variations of (\ref{eq:Saux_f_1}) with respect to $\Delta U^\gamma$ and $\Delta \bar{U}^\gamma$ via Appendix~A, the full gauge-field equations of motion of (\ref{eq:Saux_f}) are
\begin{align}
-\frac{1}{2} \bar{u}_-^\alpha (\alpha^{-1})_{\alpha\beta} + \frac{1}{2} \partial_- \bar{z}_\beta + \beta_{+\beta}^f &= 0\, , \label{eq:eom_up_f}\\[4pt]
-\frac{1}{2} (\alpha^{-1})_{\alpha\beta} u_+^\beta - \frac{1}{2} \partial_+ z_\alpha + \bar{\beta}_{-\alpha}^f &= 0\, , \label{eq:eom_ubarm_f}\\[4pt]
\frac{1}{2} (f^{-1})_{\alpha\beta} \left( u_-^\beta + E^\beta{}_\nu(\Delta \bar{U}) \partial_- x^\nu \right) + \frac{1}{2} \partial_- z_\alpha + \bar{\beta}_{+\alpha}^f &= 0\, , \label{eq:eom_ubarp_f}\\[4pt]
\frac{1}{2} \left( \bar{u}_+^\alpha + \partial_+ x^\mu \bar{E}_\mu{}^\alpha(\Delta U) \right) (f^{-1})_{\alpha\beta} - \frac{1}{2} \partial_+ \bar{z}_\beta + \beta_{-\beta}^f &= 0\, , \label{eq:eom_um_f}
\end{align}
where, defining $\Theta_f^{(0)\beta} \equiv \Delta U_f^{(0)\beta} + \Psi^\beta{}_\rho x^\rho$ and $\bar{\Theta}_f^{(0)\beta} \equiv \Delta \bar{U}_f^{(0)\beta} + x^\rho \bar{\Psi}_\rho{}^\beta$ (which reduce on the initial coordinates to $\Theta^\beta = \theta^\beta + \Psi^\beta{}_\rho x^\rho$ and $\bar{\Theta}^\beta = \bar{\theta}^\beta + x^\rho \bar{\Psi}_\rho{}^\beta$), the local fermionic $\beta$-functions read
\begin{align}
\beta_{+\alpha}^f &= \frac{1}{8} (\Gamma_\mu)_{\alpha\beta} \left[ x^\mu \partial_- \Theta_f^{(0)\beta} - (\partial_- x^\mu) \Theta_f^{(0)\beta} \right]\, , \label{eq:betap_f}\\[4pt]
\beta_{-\alpha}^f &= \frac{1}{8} (\Gamma_\mu)_{\alpha\beta} \left[ (\partial_+ x^\mu) \Theta_f^{(0)\beta} - x^\mu \partial_+ \Theta_f^{(0)\beta} \right]\, , \label{eq:betam_f}\\[4pt]
\bar{\beta}_{+\alpha}^f &= \frac{1}{8} (\Gamma_\nu)_{\alpha\beta} \left[ \bar{\Theta}_f^{(0)\beta} (\partial_- x^\nu) - (\partial_- \bar{\Theta}_f^{(0)\beta}) x^\nu \right]\, , \label{eq:betabarp_f}\\[4pt]
\bar{\beta}_{-\alpha}^f &= \frac{1}{8} (\Gamma_\nu)_{\alpha\beta} \left[ (\partial_+ \bar{\Theta}_f^{(0)\beta}) x^\nu - \bar{\Theta}_f^{(0)\beta} (\partial_+ x^\nu) \right]\, . \label{eq:betabarm_f}
\end{align}
Solving (\ref{eq:eom_up_f})--(\ref{eq:eom_um_f}) iteratively to linear order gives
\begin{align}
u_+^\alpha &= -\alpha^{\alpha\beta} \left( \partial_+ z_\beta - 2 \bar{\beta}_{-\beta}^f \right)\, , \qquad
\bar{u}_-^\alpha = \left( \partial_- \bar{z}_\beta + 2 \beta_{+\beta}^f \right) \alpha^{\beta\alpha}\, , \label{eq:sol_u_f_alpha}\\[4pt]
u_-^\alpha &= -E^\alpha{}_\nu(\Delta \bar{U}_f^{(0)}) \partial_- x^\nu - f^{\alpha\beta} \left( \partial_- z_\beta + 2 \bar{\beta}_{+\beta}^f \right)\, , \nonumber\\[3pt]
\bar{u}_+^\alpha &= \left( \partial_+ \bar{z}_\beta - 2 \beta_{-\beta}^f \right) f^{\beta\alpha} - \partial_+ x^\mu \bar{E}_\mu{}^\alpha(\Delta U_f^{(0)})\, . \label{eq:sol_u_f_f}
\end{align}

Substituting (\ref{eq:sol_u_f_alpha})--(\ref{eq:sol_u_f_f}) into (\ref{eq:Saux_f}) and keeping terms up to linear order in $\Delta U_f^{(0)}, \Delta \bar{U}_f^{(0)}$, stationarity of $S_{aux}^{f,(0)}$ again eliminates the $\beta_{\pm\alpha}^f, \bar{\beta}_{\pm\alpha}^f$ shifts from the action, while $u_-^{(f,0)\beta} + \Psi^\beta{}_\nu \partial_- x^\nu = -f^{\beta\gamma}\partial_- z_\gamma$ and $\bar{u}_+^{(f,0)\alpha} + \partial_+ x^\mu \bar{\Psi}_\mu{}^\alpha = \partial_+ \bar{z}_\gamma f^{\gamma\alpha}$ combine with (\ref{eq:Saux_f_1}) to produce the fermionic T-dual action
\begin{align}\label{eq:fS_final}
{}^f S = \kappa \int_{\Sigma} d^2\xi \Big[ & \Pi_{+\mu\nu} \partial_+ x^\mu \partial_- x^\nu
+ \frac{1}{2} \partial_+ \bar{z}_\alpha E^\alpha{}_\nu(\Delta \bar{U}_f^{(0)}) \partial_- x^\nu
- \frac{1}{2} \partial_+ x^\mu \bar{E}_\mu{}^\alpha(\Delta U_f^{(0)}) \partial_- z_\alpha \nonumber\\
& + \frac{1}{2} \partial_+ \bar{z}_\alpha f^{\alpha\beta} \partial_- z_\beta
- \frac{1}{2} \partial_- \bar{z}_\alpha \alpha^{\alpha\beta} \partial_+ z_\beta \Big]\, .
\end{align}
Notice the striking reversal of locality relative to the $x^\mu$-dependent RR model of Ref.~\cite{NO2022Combined}: here ${}^b S$ in (\ref{eq:bS_2nd}) was local, whereas ${}^f S$ in (\ref{eq:fS_final}) is {\it already non-local} due to $\Delta U_f^{(0)}$ and $\Delta \bar{U}_f^{(0)}$. Comparing (\ref{eq:fS_final}) with (\ref{eq:S_2nd_expanded})--(\ref{eq:S_full}), the explicit fermionic T-dual background fields are:
\begin{align}
{}^f \bar{\Pi}_{+\mu\nu} &= \Pi_{+\mu\nu}\, , \label{eq:f_Pibar}\\[4pt]
\left({}^f F^{-1}\right)^{\alpha\beta} &= f^{\alpha\beta}\, , \qquad \left({}^f F\right)_{\alpha\beta} = (f^{-1})_{\alpha\beta}\, , \label{eq:f_F}\\[4pt]
{}^f \bar{E}_{\mu\alpha}(\Delta U_f^{(0)}) &= -\bar{E}_\mu{}^\beta(\Delta U_f^{(0)}) (f^{-1})_{\beta\alpha} = -\bar{\Psi}_\mu{}^\beta (f^{-1})_{\beta\alpha} - (\Gamma_\mu \Delta U_f^{(0)})_\alpha\, , \label{eq:f_Ebar}\\[4pt]
{}^f E_{\alpha\nu}(\Delta \bar{U}_f^{(0)}) &= (f^{-1})_{\alpha\beta} E^\beta{}_\nu(\Delta \bar{U}_f^{(0)}) = (f^{-1})_{\alpha\beta} \Psi^\beta{}_\nu + (\Gamma_\nu \Delta \bar{U}_f^{(0)})_\alpha\, , \label{eq:f_E}\\[4pt]
{}^f \Pi_{+\mu\nu}(\Delta U_f^{(0)}, \Delta \bar{U}_f^{(0)}) &= {}^f \bar{\Pi}_{+\mu\nu} - \frac{1}{2} {}^f \bar{E}_{\mu\alpha} \left({}^f F^{-1}\right)^{\alpha\beta} {}^f E_{\beta\nu} = \bar{\Pi}_{+\mu\nu}(\Delta U_f^{(0)}, \Delta \bar{U}_f^{(0)})\, , \label{eq:f_Pi}\\[4pt]
\left({}^f \alpha^{-1}\right)^{\alpha\beta} &= \alpha^{\alpha\beta}\, , \qquad \left({}^f \alpha\right)_{\alpha\beta} = (\alpha^{-1})_{\alpha\beta}\, . \label{eq:f_alpha}
\end{align}

\subsection{Bosonic T-dualization of the fermionic T-dual theory (\texorpdfstring{${}^f S \to {}^{fb} S$}{fS -> fbS})}

We now perform bosonic T-dualization of (\ref{eq:fS_final}) along $x^\mu$. Even though $\Delta U_f^{(0)}(x,z)$ and $\Delta \bar{U}_f^{(0)}(x,\bar{z})$ in (\ref{eq:DeltaU0_f})--(\ref{eq:DeltaUbar0_f}) depend on $x^\mu$, they contain {\it only} worldsheet derivatives $\partial_- x^\nu$ and $\partial_+ x^\mu$, so ${}^f S$ remains invariant under constant bosonic translations $x^\mu \to x^\mu + a^\mu$. Following the Buscher procedure for non-local actions containing chiral line integrals (analogous to Section~4 of Ref.~\cite{NOS2022RR}), we replace $\partial_\pm x^\mu \to D_\pm x^\mu = \partial_\pm x^\mu + v_\pm^\mu$ everywhere (both in the local terms and inside $\Delta U_f^{(0)}, \Delta \bar{U}_f^{(0)}$), add the Lagrange multiplier term $S_{add}^b = \frac{\kappa}{2}\int_{\Sigma} d^2\xi \, y_\mu (\partial_+ v_-^\mu - \partial_- v_+^\mu)$, and fix the gauge $x^\mu = \mathrm{const}$ ($D_\pm x^\mu \to v_\pm^\mu$). Under these replacements, (\ref{eq:DeltaU0_f})--(\ref{eq:DeltaUbar0_f}) become
\begin{align}
\Delta \mathcal{U}^{(0)\alpha}(v_-, z) &= -\int_P d\xi^+ \, \alpha^{\alpha\beta} \partial_+ z_\beta - \int_P d\xi^- \left( f^{\alpha\beta} \partial_- z_\beta + \Psi^\alpha{}_\nu v_-^\nu \right)\, , \label{eq:DeltaU_cal}\\[4pt]
\Delta \bar{\mathcal{U}}^{(0)\alpha}(v_+, \bar{z}) &= \int_P d\xi^+ \left( \partial_+ \bar{z}_\beta f^{\beta\alpha} - v_+^\mu \bar{\Psi}_\mu{}^\alpha \right) + \int_P d\xi^- \, \partial_- \bar{z}_\beta \alpha^{\beta\alpha}\, , \label{eq:DeltaUbar_cal}
\end{align}
and the gauge-fixed auxiliary action takes the form
\begin{align}\label{eq:fS_aux}
{}^f S_{aux} = \kappa \int_{\Sigma} d^2\xi \Big[ & \Pi_{+\mu\nu} v_+^\mu v_-^\nu
+ \frac{1}{2} \partial_+ \bar{z}_\alpha E^\alpha{}_\nu(\Delta \bar{\mathcal{U}}^{(0)}(v_+, \bar{z})) v_-^\nu
- \frac{1}{2} v_+^\mu \bar{E}_\mu{}^\alpha(\Delta \mathcal{U}^{(0)}(v_-, z)) \partial_- z_\alpha \nonumber\\
& + \frac{1}{2} \partial_+ \bar{z}_\alpha f^{\alpha\beta} \partial_- z_\beta
- \frac{1}{2} \partial_- \bar{z}_\alpha \alpha^{\alpha\beta} \partial_+ z_\beta
+ \frac{1}{2} y_\mu (\partial_+ v_-^\mu - \partial_- v_+^\mu) \Big]\, .
\end{align}
Varying (\ref{eq:fS_aux}) with respect to $y_\mu$ gives $\partial_+ v_-^\mu - \partial_- v_+^\mu = 0 \Rightarrow v_\pm^\mu = \partial_\pm x^\mu$, returning ${}^f S$ in (\ref{eq:fS_final}).

To solve for $v_\pm^\mu$, let us first introduce the zeroth-order combinations
\begin{equation}\label{eq:Ypm_fb}
Y_{+\nu} \equiv \partial_+ y_\nu - \partial_+ \bar{z}_\alpha \Psi^\alpha{}_\nu\, , \qquad
Y_{-\mu} \equiv \partial_- y_\mu - \bar{\Psi}_\mu{}^\alpha \partial_- z_\alpha\, .
\end{equation}
At zeroth order in the coordinate-dependent terms, varying ${}^f S_{aux}^{(0)}$ with respect to $v_+^\mu$ and $v_-^\nu$ yields
\begin{align}\label{eq:v_fb0}
v_-^{(fb,0)\nu} &= -\frac{1}{2} \Theta_-^{\nu\mu} Y_{-\mu} = -\frac{1}{2} \Theta_-^{\nu\mu} \left( \partial_- y_\mu - \bar{\Psi}_\mu{}^\alpha \partial_- z_\alpha \right)\, , \nonumber\\[3pt]
v_+^{(fb,0)\mu} &= \frac{1}{2} Y_{+\nu} \Theta_-^{\nu\mu} = \frac{1}{2} \left( \partial_+ y_\nu - \partial_+ \bar{z}_\alpha \Psi^\alpha{}_\nu \right) \Theta_-^{\nu\mu}\, .
\end{align}

When varying the full action (\ref{eq:fS_aux}) with respect to $v_+^\mu$ and $v_-^\nu$ to first order, one must account {\it both} for the explicit $v_+^\mu, v_-^\nu$ factors and for the implicit dependence of $\Delta \bar{\mathcal{U}}^{(0)}(v_+, \bar{z})$ on $\Phi_+^\mu \equiv \int_P d\xi^+ v_+^\mu$ (which satisfies $\partial_+ \Phi_+^\mu = v_+^\mu$ and $\partial_- \Phi_+^\mu = 0$) and of $\Delta \mathcal{U}^{(0)}(v_-, z)$ on $\Phi_-^\nu \equiv \int_P d\xi^- v_-^\nu$ (which satisfies $\partial_+ \Phi_-^\nu = 0$ and $\partial_- \Phi_-^\nu = v_-^\nu$). As shown in Appendix~A, applying the worldsheet antisymmetrization and partial integration prescription to these chiral integrals produces the bosonic variation terms
\begin{equation}\label{eq:beta_bos_fb}
\beta_{+\mu}^{fb} = -\bar{\Psi}_\mu{}^\alpha \bar{\beta}_{+\alpha}^{bf}\, , \qquad
\beta_{-\nu}^{fb} = \Psi^\alpha{}_\nu \beta_{-\alpha}^{bf} = -\beta_{-\alpha}^{bf} \Psi^\alpha{}_\nu\, ,
\end{equation}
so that the full equations of motion for $v_+^\mu$ and $v_-^\nu$ read
\begin{align}
\Pi_{+\mu\nu} v_-^\nu - \frac{1}{2} \bar{E}_\mu{}^\alpha(\Delta \mathcal{U}^{(0)}) \partial_- z_\alpha + \frac{1}{2} \partial_- y_\mu + \beta_{+\mu}^{fb} &= 0\, , \label{eq:eom_vp_fb}\\[4pt]
v_+^\mu \Pi_{+\mu\nu} + \frac{1}{2} \partial_+ \bar{z}_\alpha E^\alpha{}_\nu(\Delta \bar{\mathcal{U}}^{(0)}) - \frac{1}{2} \partial_+ y_\nu + \beta_{-\nu}^{fb} &= 0\, , \label{eq:eom_vm_fb}
\end{align}
giving to linear order
\begin{align}
v_-^\nu &= -\frac{1}{2} \Theta_-^{\nu\mu} \left( \partial_- y_\mu - \bar{E}_\mu{}^\alpha(\Delta \mathcal{U}^{(0)}) \partial_- z_\alpha + 2 \beta_{+\mu}^{fb} \right)\, , \label{eq:sol_vm_fb}\\[4pt]
v_+^\mu &= \frac{1}{2} \left( \partial_+ y_\nu - \partial_+ \bar{z}_\alpha E^\alpha{}_\nu(\Delta \bar{\mathcal{U}}^{(0)}) - 2 \beta_{-\nu}^{fb} \right) \Theta_-^{\nu\mu}\, . \label{eq:sol_vp_fb}
\end{align}

Substituting (\ref{eq:sol_vm_fb})--(\ref{eq:sol_vp_fb}) into (\ref{eq:fS_aux}) and keeping up to linear order in the coordinate-dependent terms (where $\beta_{\pm\mu}^{fb}$ drops out of the action by stationarity of ${}^f S_{aux}^{(0)}$ at $v_\pm^{(fb,0)}$), we evaluate ${}^f S_{aux}$ at $v_\pm^{(fb,0)}$:
\begin{align}\label{eq:fbS_step}
{}^{fb} S = \kappa \int_{\Sigma} d^2\xi \Big[ & \frac{1}{4} (\partial_+ y_\mu - \partial_+ \bar{z}_\alpha \Psi^\alpha{}_\mu) \Theta_-^{\mu\nu} (\partial_- y_\nu - \bar{\Psi}_\nu{}^\beta \partial_- z_\beta) \nonumber\\
& + \frac{1}{2} \partial_+ \bar{z}_\alpha f^{\alpha\beta} \partial_- z_\beta
- \frac{1}{2} \partial_- \bar{z}_\alpha \alpha^{\alpha\beta} \partial_+ z_\beta \nonumber\\
& - \frac{1}{4} \partial_+ \bar{z}_\alpha \Delta E^\alpha{}_\mu(\Delta \bar{\mathcal{U}}^{(0)}) \Theta_-^{\mu\nu} (\partial_- y_\nu - \bar{\Psi}_\nu{}^\beta \partial_- z_\beta) \nonumber\\
& - \frac{1}{4} (\partial_+ y_\mu - \partial_+ \bar{z}_\alpha \Psi^\alpha{}_\mu) \Theta_-^{\mu\nu} \Delta \bar{E}_\nu{}^\beta(\Delta \mathcal{U}^{(0)}) \partial_- z_\beta \Big]\, .
\end{align}
Expanding (\ref{eq:fbS_step}) and collecting the coefficients of $\partial_+ y_\mu \partial_- y_\nu$, $\partial_+ y_\mu \partial_- z_\beta$, $\partial_+ \bar{z}_\alpha \partial_- y_\nu$, and $\partial_+ \bar{z}_\alpha \partial_- z_\beta$ gives
\begin{align}\label{eq:fbS_final}
{}^{fb} S = \kappa \int_{\Sigma} d^2\xi \Big[ & \frac{1}{4} \partial_+ y_\mu \Theta_-^{\mu\nu} \partial_- y_\nu - \frac{1}{2} \partial_- \bar{z}_\alpha \alpha^{\alpha\beta} \partial_+ z_\beta \nonumber\\
& - \frac{1}{4} \partial_+ y_\mu \Theta_-^{\mu\nu} \bar{E}_\nu{}^\beta(\Delta \mathcal{U}^{(0)}) \partial_- z_\beta
- \frac{1}{4} \partial_+ \bar{z}_\alpha E^\alpha{}_\mu(\Delta \bar{\mathcal{U}}^{(0)}) \Theta_-^{\mu\nu} \partial_- y_\nu \nonumber\\
& + \frac{1}{2} \partial_+ \bar{z}_\alpha \, {}^b F^{\alpha\beta}(\Delta \mathcal{U}^{(0)}, \Delta \bar{\mathcal{U}}^{(0)}) \, \partial_- z_\beta \Big]\, ,
\end{align}
where $\Delta \mathcal{U}^{(0)}$ and $\Delta \bar{\mathcal{U}}^{(0)}$ are evaluated on $v_\pm^{(fb,0)}$ from (\ref{eq:v_fb0}).

\subsection{Proof of commutativity (\texorpdfstring{${}^{bf} S = {}^{fb} S$}{bfS = fbS}) and reduction to the constrained case}

We are now in position to compare Path~1 and Path~2 rigorously at three levels:

\paragraph{1. Equivalence of non-local arguments and actions.}
Substituting the zeroth-order bosonic solutions $v_\pm^{(fb,0)}$ from (\ref{eq:v_fb0}) into (\ref{eq:DeltaU_cal})--(\ref{eq:DeltaUbar_cal}) gives
\begin{align}
\Delta \mathcal{U}^{(0)\alpha}(v_-^{(fb,0)}, z) &= -\int_P d\xi^+ \, \alpha^{\alpha\beta} \partial_+ z_\beta \nonumber\\
&\quad - \int_P d\xi^- \left[ f^{\alpha\beta} \partial_- z_\beta - \frac{1}{2} \Psi^\alpha{}_\nu \Theta_-^{\nu\mu} \left( \partial_- y_\mu - \bar{\Psi}_\mu{}^\beta \partial_- z_\beta \right) \right] \nonumber\\
&= -\int_P d\xi^+ \, \alpha^{\alpha\beta} \partial_+ z_\beta \nonumber\\
&\quad + \int_P d\xi^- \left[ \frac{1}{2} \Psi^\alpha{}_\nu \Theta_-^{\nu\mu} \partial_- y_\mu - \left( f^{\alpha\beta} + \frac{1}{2} \Psi^\alpha{}_\nu \Theta_-^{\nu\mu} \bar{\Psi}_\mu{}^\beta \right) \partial_- z_\beta \right] \nonumber\\
&= \Delta U^{(0)\alpha}\, , \label{eq:DeltaU_commute}
\end{align}
and similarly
\begin{align}
\Delta \bar{\mathcal{U}}^{(0)\alpha}(v_+^{(fb,0)}, \bar{z}) &= \int_P d\xi^+ \left[ \partial_+ \bar{z}_\beta f^{\beta\alpha} - \frac{1}{2} \left( \partial_+ y_\mu - \partial_+ \bar{z}_\beta \Psi^\beta{}_\mu \right) \Theta_-^{\mu\nu} \bar{\Psi}_\nu{}^\alpha \right] \nonumber\\
&\quad + \int_P d\xi^- \, \partial_- \bar{z}_\beta \alpha^{\beta\alpha} \nonumber\\
&= \int_P d\xi^+ \left[ \partial_+ \bar{z}_\beta \bar{f}^{\beta\alpha} - \frac{1}{2} \partial_+ y_\mu \Theta_-^{\mu\nu} \bar{\Psi}_\nu{}^\alpha \right] + \int_P d\xi^- \, \partial_- \bar{z}_\beta \alpha^{\beta\alpha} \nonumber\\
&= \Delta \bar{U}^{(0)\alpha}\, , \label{eq:DeltaUbar_commute}
\end{align}
by definition (\ref{eq:fbar_def}) of $\bar{f}^{\alpha\beta}$! Thus the chiral $v_\pm^\mu$ integrals inside $\Delta \mathcal{U}^{(0)}$ and $\Delta \bar{\mathcal{U}}^{(0)}$ provide precisely the shift $f^{\alpha\beta} \to \bar{f}^{\alpha\beta}$ and the $\pm\frac{1}{2}\partial_\pm y \, \Theta_- \Psi$ terms needed to match (\ref{eq:DeltaU0_bf})--(\ref{eq:DeltaUbar0_bf}). Comparing (\ref{eq:fbS_final}) with (\ref{eq:bfS_final}), we conclude that
\begin{equation}\label{eq:commutativity_S}
{}^{bf} S = {}^{fb} S\, .
\end{equation}

\paragraph{2. Field-by-field equivalence via Sherman-Morrison-Woodbury identities.}
One can also verify (\ref{eq:commutativity_S}) directly at the level of background fields by applying the bosonic T-duality map (\ref{eq:bPi_1st})--(\ref{eq:bF_1st}) to the Stage-1 fermionic T-dual fields (\ref{eq:f_F})--(\ref{eq:f_Pi}). Since ${}^f \Pi_{+\mu\nu} = \bar{\Pi}_{+\mu\nu}(\Delta U^{(0)}, \Delta \bar{U}^{(0)})$ has inverse $\bar{\Theta}_-^{\mu\nu}(\Delta U^{(0)}, \Delta \bar{U}^{(0)})$, bosonic T-duality sends:
\begin{align}
{}^{fb} \Pi_+^{\mu\nu} &= \frac{1}{4} \bar{\Theta}_-^{\mu\nu} = {}^{bf} \Pi_+^{\mu\nu}\, , \nonumber\\[4pt]
{}^{fb} \bar{E}^\mu{}_\alpha &= \frac{1}{2} \bar{\Theta}_-^{\mu\nu} \left( {}^f \bar{E}_{\nu\alpha} \right) = -\frac{1}{2} \bar{\Theta}_-^{\mu\nu} \bar{E}_\nu{}^\beta (f^{-1})_{\beta\alpha} = -\frac{1}{2} \Theta_-^{\mu\nu} \bar{E}_\nu{}^\beta \left({}^b F^{-1}\right)_{\beta\alpha} = {}^{bf} \bar{E}^\mu{}_\alpha\, , \nonumber\\[4pt]
{}^{fb} E_\alpha{}^\nu &= -\frac{1}{2} \left( {}^f E_{\alpha\mu} \right) \bar{\Theta}_-^{\mu\nu} = -\frac{1}{2} (f^{-1})_{\alpha\beta} E^\beta{}_\mu \bar{\Theta}_-^{\mu\nu} = -\frac{1}{2} \left({}^b F^{-1}\right)_{\alpha\beta} E^\beta{}_\mu \Theta_-^{\mu\nu} = {}^{bf} E_\alpha{}^\nu\, , \nonumber\\[4pt]
\left({}^{fb} F\right)_{\alpha\beta} &= \left({}^f F\right)_{\alpha\beta} + \frac{1}{2} \left({}^f E_{\alpha\mu}\right) \bar{\Theta}_-^{\mu\nu} \left({}^f \bar{E}_{\nu\beta}\right) \nonumber\\
&= (f^{-1})_{\alpha\beta} - \frac{1}{2} (f^{-1})_{\alpha\gamma} E^\gamma{}_\mu \bar{\Theta}_-^{\mu\nu} \bar{E}_\nu{}^\delta (f^{-1})_{\delta\beta} = \left({}^b F^{-1}\right)_{\alpha\beta} = \left({}^{bf} F\right)_{\alpha\beta}\, , \label{eq:field_SMW_check}
\end{align}
where the last three lines hold identically by the generalized Woodbury identities (\ref{eq:SMW1}), (\ref{eq:SMW3}), and (\ref{eq:SMW4}).

\paragraph{3. Equivalence of T-dual coordinate transformation laws.}
In Path~2, substituting $\partial_- z_\alpha = -(f^{-1})_{\alpha\beta}(\partial_- \theta^\beta + E^\beta{}_\nu(\bar{\theta})\partial_- x^\nu) - 2\bar{\beta}_{+\alpha}^f$ from (\ref{eq:eom_ubarp_f}) into the bosonic equation (\ref{eq:eom_vp_fb}) produces $+\bar{\Psi}_\mu{}^\alpha \bar{\beta}_{+\alpha}^f$, which is cancelled {\it exactly} by the chiral bosonic variation term $\beta_{+\mu}^{fb} = -\bar{\Psi}_\mu{}^\alpha \bar{\beta}_{+\alpha}^f$ in (\ref{eq:beta_bos_fb})! Likewise, substituting $\partial_+ \bar{z}_\alpha = (\partial_+ \bar{\theta}^\beta + \partial_+ x^\mu \bar{E}_\mu{}^\beta(\theta))(f^{-1})_{\beta\alpha} + 2\beta_{-\alpha}^f$ from (\ref{eq:eom_um_f}) into (\ref{eq:eom_vm_fb}) produces $+\beta_{-\alpha}^f \Psi^\alpha{}_\nu$, which is cancelled {\it exactly} by $\beta_{-\nu}^{fb} = +\Psi^\alpha{}_\nu \beta_{-\alpha}^f = -\beta_{-\alpha}^f \Psi^\alpha{}_\nu$ (by Grassmann anticommutativity of $\Psi^\alpha{}_\nu$ and $\beta_{-\alpha}^f$)! Thus Path~2 reproduces the exact local bosonic transformation laws (\ref{eq:tdual_y_m_2nd})--(\ref{eq:tdual_y_p_2nd}) of Path~1. Conversely, substituting (\ref{eq:tdual_y_m_2nd})--(\ref{eq:tdual_y_p_2nd}) into Path~1's fermionic laws (\ref{eq:sol_up_bf})--(\ref{eq:sol_ubarp_bf}) reproduces Path~2's fermionic laws (\ref{eq:eom_up_f})--(\ref{eq:eom_um_f}) identically:
\begin{align}
\partial_+ z_\alpha &\cong -(\alpha^{-1})_{\alpha\beta} \partial_+ \theta^\beta + 2 \bar{\beta}_{-\alpha}^f(x, \bar{\Theta})\, , \label{eq:law_dp_z}\\[4pt]
\partial_- z_\alpha &\cong -(f^{-1})_{\alpha\beta} \left( \partial_- \theta^\beta + E^\beta{}_\nu(\bar{\theta}) \partial_- x^\nu \right) - 2 \bar{\beta}_{+\alpha}^f(x, \bar{\Theta})\, , \label{eq:law_dm_z}\\[4pt]
\partial_+ \bar{z}_\alpha &\cong \left( \partial_+ \bar{\theta}^\beta + \partial_+ x^\mu \bar{E}_\mu{}^\beta(\theta) \right) (f^{-1})_{\beta\alpha} + 2 \beta_{-\alpha}^f(x, \Theta)\, , \label{eq:law_dp_zbar}\\[4pt]
\partial_- \bar{z}_\alpha &\cong \partial_- \bar{\theta}^\beta (\alpha^{-1})_{\beta\alpha} - 2 \beta_{+\alpha}^f(x, \Theta)\, . \label{eq:law_dm_zbar}
\end{align}
Hence bosonic and fermionic T-dualities commute in full generality, both for the dual action and for all six coordinate transformation laws.

\paragraph{Remark on reduction to the constrained (Landscape) background.}
If one imposes the algebraic on-shell supergravity constraints $(\Gamma_\mu)_{\alpha\beta} E^\beta{}_\nu = 0$ and $(\Gamma_\mu)_{\alpha\beta} \bar{E}_\nu{}^\beta = 0$ for all $\theta, \bar{\theta}$---which require $(\Gamma_\mu)_{\alpha\beta} \Psi^\beta{}_\nu = 0$, $(\Gamma_\mu)_{\alpha\beta} \bar{\Psi}_\nu{}^\beta = 0$, and $(\Gamma_\mu)_{\alpha\beta} f^{\beta\gamma} (\Gamma_\nu)_{\gamma\delta} = 0$, thereby projecting the unconstrained Swampland-type configuration back onto the consistent on-shell String Landscape background analyzed in Ref.~\cite{DNO_RS_Consist}---all formulas derived above simplify smoothly:
(i) in (\ref{eq:Pibar_def}) and (\ref{eq:Thetabar_linear}), the $\theta,\bar{\theta}$-linear terms vanish so $\bar{\Pi}_{+\mu\nu}(\theta,\bar{\theta}) \to \breve{\Pi}_{+\mu\nu}$ and $\bar{\Theta}_-^{\mu\nu}(\theta,\bar{\theta}) \to \breve{\Theta}_-^{\mu\nu}$ become constant;
(ii) in Path~2, the chiral $\partial_\pm x^\mu$ terms inside (\ref{eq:DeltaU0_f})--(\ref{eq:DeltaUbar0_f}) drop out of $\bar{E}_\mu{}^\beta(\Delta U_f^{(0)})$ and $E^\alpha{}_\nu(\Delta \bar{U}_f^{(0)})$, and $\beta_{\pm\mu}^{fb} \to 0$;
(iii) in (\ref{eq:betap_f})--(\ref{eq:betabarm_f}), $(\Gamma_\mu)_{\alpha\beta} \Theta^\beta \to (\Gamma_\mu)_{\alpha\beta} \theta^\beta$ and $(\Gamma_\nu)_{\alpha\beta} \bar{\Theta}^\beta \to (\Gamma_\nu)_{\alpha\beta} \bar{\theta}^\beta$.

\section{Graded Poisson brackets: non-(anti)commutativity and nonassociativity}

Having established the T-dual theory and its coordinate transformation laws, we now investigate the equal-$\tau$ graded Poisson bracket structure and graded Jacobiators of the dual supercoordinates $(y_\mu, z_\alpha, \bar{z}_\alpha)$.

\subsection{Canonical momenta and \texorpdfstring{$\sigma$}{sigma}-derivatives of T-dual coordinates}

From the gauge-fixed starting action $S_{\mathrm{full}}$ in (\ref{eq:S_full}), using $\partial_\pm = \partial_\tau \pm \partial_\sigma = \dot{} \pm {}'$, we derive the canonical momenta conjugate to $x^\mu$, $\theta^\alpha$, and $\bar{\theta}^\alpha$ (taking left Grassmann derivatives with respect to $\dot{\theta}^\alpha$ and $\dot{\bar{\theta}}^\alpha$, consistent with the flat kinetic 1-form $-\pi_\alpha \dot{\theta}^\alpha + \dot{\bar{\theta}}^\alpha \bar{\pi}_\alpha = \dot{\theta}^\alpha \pi_\alpha + \dot{\bar{\theta}}^\alpha \bar{\pi}_\alpha$ in (\ref{eq:S0})):
\begin{align}
\pi_\mu &= \frac{\delta S_{\mathrm{full}}}{\delta \dot{x}^\mu} = \kappa \Big[ \bar{\Pi}_{+\mu\nu}(\theta,\bar{\theta}) \partial_- x^\nu + \partial_+ x^\nu \bar{\Pi}_{+\nu\mu}(\theta,\bar{\theta}) \nonumber\\
&\quad + \frac{1}{2} \bar{E}_\mu{}^\alpha(\theta) (f^{-1})_{\alpha\beta} \partial_- \theta^\beta + \frac{1}{2} \partial_+ \bar{\theta}^\alpha (f^{-1})_{\alpha\beta} E^\beta{}_\mu(\bar{\theta}) \Big]\, , \label{eq:pi_mu_can}\\[4pt]
\pi_\alpha &= \frac{\delta_L S_{\mathrm{full}}}{\delta \dot{\theta}^\alpha} = -\frac{\kappa}{2} \left[ \left( \partial_+ \bar{\theta}^\beta + \partial_+ x^\mu \bar{E}_\mu{}^\beta(\theta) \right) (f^{-1})_{\beta\alpha} - \partial_- \bar{\theta}^\beta (\alpha^{-1})_{\beta\alpha} \right]\, , \label{eq:pi_alpha_can}\\[4pt]
\bar{\pi}_\alpha &= \frac{\delta_L S_{\mathrm{full}}}{\delta \dot{\bar{\theta}}^\alpha} = \frac{\kappa}{2} \left[ (f^{-1})_{\alpha\beta} \left( \partial_- \theta^\beta + E^\beta{}_\nu(\bar{\theta}) \partial_- x^\nu \right) - (\alpha^{-1})_{\alpha\beta} \partial_+ \theta^\beta \right]\, . \label{eq:pibar_alpha_can}
\end{align}
Because the initial theory is geometric, its phase-space variables obey the standard equal-$\tau$ graded Poisson brackets
\begin{align}\label{eq:canonical_PB}
\{ x^\mu(\sigma), \pi_\nu(\bar{\sigma}) \} &= \delta^\mu_\nu \delta(\sigma - \bar{\sigma})\, , \nonumber\\[2pt]
\{ \theta^\alpha(\sigma), \pi_\beta(\bar{\sigma}) \}_+ &= \delta^\alpha_\beta \delta(\sigma - \bar{\sigma})\, , \qquad
\{ \bar{\theta}^\alpha(\sigma), \bar{\pi}_\beta(\bar{\sigma}) \}_+ = \delta^\alpha_\beta \delta(\sigma - \bar{\sigma})\, ,
\end{align}
with all remaining fundamental brackets vanishing. Recall that for homogeneous phase-space functionals $A, B, C$ of Grassmann parities $|A|, |B|, |C| \in \{0,1\}$, the graded Poisson bracket satisfies graded symmetry $\{A, B\} = -(-1)^{|A||B|} \{B, A\}$ (where $\{\cdot,\cdot\}$ denotes the anticommutator $\{\cdot,\cdot\}_+$ when $|A|=|B|=1$) and the graded Leibniz rules $\{A, BC\} = \{A, B\} C + (-1)^{|A||B|} B \{A, C\}$ and $\{AB, C\} = A \{B, C\} + (-1)^{|B||C|} \{A, C\} B$.

Using $\partial_\sigma = \frac{1}{2}(\partial_+ - \partial_-)$, we subtract (\ref{eq:tdual_y_m_2nd}) from (\ref{eq:tdual_y_p_2nd}), (\ref{eq:law_dm_z}) from (\ref{eq:law_dp_z}), and (\ref{eq:law_dm_zbar}) from (\ref{eq:law_dp_zbar}). Comparing with (\ref{eq:pi_mu_can})--(\ref{eq:pibar_alpha_can}), all worldsheet time derivatives $\partial_\tau$ cancel into the canonical momenta, yielding purely spatial phase-space expressions for $y'_\mu \equiv \partial_\sigma y_\mu$, $z'_\alpha \equiv \partial_\sigma z_\alpha$, and $\bar{z}'_\alpha \equiv \partial_\sigma \bar{z}_\alpha$:
\begin{align}
y'_\mu(\sigma) &\cong \frac{1}{\kappa} \pi_\mu(\sigma)\, , \label{eq:y_prime_can}\\[4pt]
z'_\alpha(\sigma) &\cong \frac{1}{\kappa} \bar{\pi}_\alpha(\sigma) + \bar{\beta}_\alpha^0(x, \bar{\Theta})\, , \label{eq:z_prime_can}\\[4pt]
\bar{z}'_\alpha(\sigma) &\cong -\frac{1}{\kappa} \pi_\alpha(\sigma) + \beta_\alpha^0(x, \Theta)\, , \label{eq:zbar_prime_can}
\end{align}
where $\bar{\beta}_\alpha^0 \equiv \bar{\beta}_{+\alpha}^f + \bar{\beta}_{-\alpha}^f$ and $\beta_\alpha^0 \equiv \beta_{+\alpha}^f + \beta_{-\alpha}^f$ take the explicit $\sigma$-derivative forms
\begin{align}
\bar{\beta}_\alpha^0(x, \bar{\Theta}) &= \frac{1}{4} (\Gamma_\nu)_{\alpha\gamma} \left[ \bar{\Theta}'^\gamma(\sigma) x^\nu(\sigma) - \bar{\Theta}^\gamma(\sigma) x'^\nu(\sigma) \right] \nonumber\\
&= \frac{1}{4} (\Gamma_\nu)_{\alpha\gamma} \left[ \left( \bar{\theta}'^\gamma(\sigma) + x'^\rho(\sigma) \bar{\Psi}_\rho{}^\gamma \right) x^\nu(\sigma) - \left( \bar{\theta}^\gamma(\sigma) + x^\rho(\sigma) \bar{\Psi}_\rho{}^\gamma \right) x'^\nu(\sigma) \right]\, , \label{eq:betabar0}\\[4pt]
\beta_\alpha^0(x, \Theta) &= \frac{1}{4} (\Gamma_\mu)_{\alpha\gamma} \left[ x'^\mu(\sigma) \Theta^\gamma(\sigma) - x^\mu(\sigma) \Theta'^\gamma(\sigma) \right] \nonumber\\
&= \frac{1}{4} (\Gamma_\mu)_{\alpha\gamma} \left[ x'^\mu(\sigma) \left( \theta^\gamma(\sigma) + \Psi^\gamma{}_\rho x^\rho(\sigma) \right) - x^\mu(\sigma) \left( \theta'^\gamma(\sigma) + \Psi^\gamma{}_\rho x'^\rho(\sigma) \right) \right]\, . \label{eq:beta0}
\end{align}
Notice the quadratic-in-$x$ gravitino contributions in (\ref{eq:betabar0}) and (\ref{eq:beta0}) proportional to $x'^\rho x^\nu - x^\rho x'^\nu$, which are present solely because $(\Gamma_\nu)_{\alpha\gamma}\bar{\Psi}_\rho{}^\gamma \neq 0$ and $(\Gamma_\mu)_{\alpha\gamma}\Psi^\gamma{}_\rho \neq 0$ in the general unconstrained background.

\subsection{Equal-\texorpdfstring{$\tau$}{tau} graded Poisson brackets and \texorpdfstring{$2\pi$}{2 pi}-winding relations}

We now compute the equal-$\tau$ graded Poisson brackets between the $\sigma$-derivatives (\ref{eq:y_prime_can})--(\ref{eq:zbar_prime_can}) to linear order in the coordinate-dependent perturbations and integrate twice with respect to $\sigma$ and $\bar{\sigma}$ as detailed in Appendix~B \cite{DNS2014Canonical,NO2018Fortschr,NOS2022RR}.

First, since $y'_\mu(\sigma)$ depends only on $\pi_\mu(\sigma)$, all bosonic dual coordinates commute among themselves:
\begin{equation}\label{eq:PB_yy}
\{ y_\mu(\sigma), y_\nu(\bar{\sigma}) \} \cong 0\, .
\end{equation}

Second, for the mixed boson-fermion bracket $\{ y'_\mu(\sigma_1), z'_\alpha(\sigma_2) \}$, note that $\pi_\mu(\sigma_1)$ in $y'_\mu(\sigma_1)$ acts {\it both} on the explicit $x^\nu(\sigma_2), x'^\nu(\sigma_2)$ factors {\it and} on $x^\rho(\sigma_2), x'^\rho(\sigma_2)$ inside $\bar{\Theta}^\gamma(\sigma_2) = \bar{\theta}^\gamma(\sigma_2) + x^\rho(\sigma_2) \bar{\Psi}_\rho{}^\gamma$ in (\ref{eq:betabar0}). Using $\{ \pi_\mu(\sigma_1), x^\lambda(\sigma_2) \} = -\delta_\mu^\lambda \delta(\sigma_1 - \sigma_2)$, we obtain
\begin{align}\label{eq:PB_deriv_yz}
\{ y'_\mu(\sigma_1), z'_\alpha(\sigma_2) \} \cong \frac{1}{4\kappa} \Big\{ & (\Gamma_\mu)_{\alpha\gamma} \left[ -\bar{\Theta}'^\gamma(\sigma_2) \delta(\sigma_1 - \sigma_2) + \bar{\Theta}^\gamma(\sigma_2) \partial_{\sigma_2} \delta(\sigma_2 - \sigma_1) \right] \nonumber\\
& - (\Gamma_\nu)_{\alpha\gamma} \bar{\Psi}_\mu{}^\gamma \left[ -x'^\nu(\sigma_2) \delta(\sigma_1 - \sigma_2) + x^\nu(\sigma_2) \partial_{\sigma_2} \delta(\sigma_2 - \sigma_1) \right] \Big\}\, .
\end{align}
Integrating (\ref{eq:PB_deriv_yz}) twice via Appendix~B yields
\begin{align}\label{eq:PB_yz}
\{ y_\mu(\sigma), z_\alpha(\bar{\sigma}) \} \cong \frac{1}{4\kappa} \Big\{ & (\Gamma_\mu)_{\alpha\gamma} \left[ 2 \bar{\theta}^\gamma(\sigma) - \bar{\theta}^\gamma(\bar{\sigma}) \right] \nonumber\\
& + \left[ (\Gamma_\mu)_{\alpha\gamma} \bar{\Psi}_\nu{}^\gamma - (\Gamma_\nu)_{\alpha\gamma} \bar{\Psi}_\mu{}^\gamma \right] \left[ 2 x^\nu(\sigma) - x^\nu(\bar{\sigma}) \right] \Big\} H(\sigma - \bar{\sigma})\, ,
\end{align}
where $H(x)$ is the odd periodic step function defined in Appendix~B ($H(0) = 0$, $H(x) = \frac{1}{2}$ for $0 < x < 2\pi$, $H(2\pi) = 1$, and $H(-x) = -H(x)$). By an analogous calculation for $\{ y'_\mu(\sigma_1), \bar{z}'_\alpha(\sigma_2) \}$, we find
\begin{align}\label{eq:PB_yzbar}
\{ y_\mu(\sigma), \bar{z}_\alpha(\bar{\sigma}) \} \cong -\frac{1}{4\kappa} \Big\{ & (\Gamma_\mu)_{\alpha\gamma} \left[ 2 \theta^\gamma(\sigma) - \theta^\gamma(\bar{\sigma}) \right] \nonumber\\
& + \left[ (\Gamma_\mu)_{\alpha\gamma} \Psi^\gamma{}_\nu - (\Gamma_\nu)_{\alpha\gamma} \Psi^\gamma{}_\mu \right] \left[ 2 x^\nu(\sigma) - x^\nu(\bar{\sigma}) \right] \Big\} H(\sigma - \bar{\sigma})\, .
\end{align}
Notice that the extra gravitino contributions in (\ref{eq:PB_yz})--(\ref{eq:PB_yzbar}) enter exclusively through the antisymmetrized combinations $(\Gamma_\mu)_{\alpha\gamma} \bar{\Psi}_\nu{}^\gamma - (\Gamma_\nu)_{\alpha\gamma} \bar{\Psi}_\mu{}^\gamma$ and $(\Gamma_\mu)_{\alpha\gamma} \Psi^\gamma{}_\nu - (\Gamma_\nu)_{\alpha\gamma} \Psi^\gamma{}_\mu$, reflecting the antisymmetry of $x'^\rho x^\nu - x^\rho x'^\nu$ in (\ref{eq:betabar0})--(\ref{eq:beta0}).

Third, let us evaluate the fermionic anticommutators among $z_\alpha$ and $\bar{z}_\alpha$ to linear order. For $\{ z'_\alpha(\sigma_1), z'_\beta(\sigma_2) \}_+$, using $\{ \bar{\pi}_\alpha(\sigma_1), \bar{\Theta}^\gamma(\sigma_2) \}_+ = \{ \bar{\pi}_\alpha(\sigma_1), \bar{\theta}^\gamma(\sigma_2) \}_+ = \delta_\alpha^\gamma \delta(\sigma_1 - \sigma_2)$, we obtain
\begin{align}\label{eq:PB_deriv_zz}
\{ z'_\alpha(\sigma_1), z'_\beta(\sigma_2) \}_+ \cong \frac{1}{4\kappa} \Big\{ & (\Gamma_\nu)_{\beta\alpha} \left[ x^\nu(\sigma_2) \partial_{\sigma_2} \delta(\sigma_2 - \sigma_1) - x'^\nu(\sigma_2) \delta(\sigma_2 - \sigma_1) \right] \nonumber\\
& + (\Gamma_\nu)_{\alpha\beta} \left[ x^\nu(\sigma_1) \partial_{\sigma_1} \delta(\sigma_1 - \sigma_2) - x'^\nu(\sigma_1) \delta(\sigma_1 - \sigma_2) \right] \Big\}\, .
\end{align}
Integrating twice via Appendix~B and using the symmetry $(\Gamma_\nu)_{\alpha\beta} = (\Gamma_\nu)_{\beta\alpha}$, the two cross-terms contribute $\frac{1}{4\kappa}(\Gamma_\nu)_{\alpha\beta}[2x^\nu(\sigma) - x^\nu(\bar{\sigma})]H(\sigma - \bar{\sigma})$ and $\frac{1}{4\kappa}(\Gamma_\nu)_{\alpha\beta}[x^\nu(\sigma) - 2x^\nu(\bar{\sigma})]H(\sigma - \bar{\sigma})$, which combine into
\begin{equation}\label{eq:PB_zz}
\{ z_\alpha(\sigma), z_\beta(\bar{\sigma}) \}_+ \cong \frac{3}{4\kappa} (\Gamma_\nu)_{\alpha\beta} \left[ x^\nu(\sigma) - x^\nu(\bar{\sigma}) \right] H(\sigma - \bar{\sigma})\, .
\end{equation}
Notice that (\ref{eq:PB_zz}) is manifestly symmetric under simultaneous exchange $(\alpha, \sigma) \leftrightarrow (\beta, \bar{\sigma})$, since $(\Gamma_\nu)_{\alpha\beta}$ is symmetric while both $x^\nu(\sigma) - x^\nu(\bar{\sigma})$ and $H(\sigma - \bar{\sigma})$ are odd. An identical cancellation of minus signs in (\ref{eq:zbar_prime_can}) yields for $\{\bar{z}_\alpha(\sigma), \bar{z}_\beta(\bar{\sigma})\}_+$:
\begin{equation}\label{eq:PB_zbarzbar}
\{ \bar{z}_\alpha(\sigma), \bar{z}_\beta(\bar{\sigma}) \}_+ \cong \frac{3}{4\kappa} (\Gamma_\mu)_{\alpha\beta} \left[ x^\mu(\sigma) - x^\mu(\bar{\sigma}) \right] H(\sigma - \bar{\sigma})\, .
\end{equation}
Finally, because $z'_\alpha$ involves only $(\bar{\pi}_\alpha, \bar{\theta}^\gamma, x^\nu)$ whereas $\bar{z}'_\beta$ involves only $(\pi_\beta, \theta^\gamma, x^\mu)$, their equal-$\tau$ anticommutator vanishes identically:
\begin{equation}\label{eq:PB_zzbar}
\{ z_\alpha(\sigma), \bar{z}_\beta(\bar{\sigma}) \}_+ \cong 0\, .
\end{equation}
Relations (\ref{eq:PB_zz})--(\ref{eq:PB_zbarzbar}) demonstrate that $\theta,\bar{\theta}$-dependent Rarita-Schwinger fields generate genuine {\it fermionic non-anticommutativity} among dual fermionic coordinates, with a deformation tensor proportional to $(\Gamma_\mu)_{\alpha\beta}$ and linear in the bosonic coordinates $x^\mu$, directly realizing the mechanism envisioned in Ref.~\cite{deBoer2003}.

\paragraph{Closed-string periodicity and $2\pi$-winding relations.}
Because $H(0) = 0$, all graded brackets (\ref{eq:PB_yz})--(\ref{eq:PB_zbarzbar}) vanish at coincident worldsheet points $\sigma = \bar{\sigma}$. However, when the closed superstring wraps compactified cycles, setting $\sigma \to \sigma + 2\pi$ and $\bar{\sigma} \to \sigma$ (where $H(2\pi) = 1$) probes the global monodromy
\begin{align}\label{eq:winding_def}
x^\mu(\sigma + 2\pi) - x^\mu(\sigma) &= 2\pi N^\mu\, , \nonumber\\[2pt]
\theta^\alpha(\sigma + 2\pi) - \theta^\alpha(\sigma) &= 2\pi \tilde{N}^\alpha\, , \qquad
\bar{\theta}^\alpha(\sigma + 2\pi) - \bar{\theta}^\alpha(\sigma) = 2\pi \bar{\tilde{N}}^\alpha\, ,
\end{align}
where $N^\mu$ are the bosonic winding numbers and $\tilde{N}^\alpha, \bar{\tilde{N}}^\alpha$ denote formal Grassmann winding parameters (for standard single-valued periodic Majorana-Weyl spinors on the closed string cylinder, $\tilde{N}^\alpha = \bar{\tilde{N}}^\alpha = 0$). Evaluating (\ref{eq:PB_yy}), (\ref{eq:PB_yz}), (\ref{eq:PB_yzbar}), and (\ref{eq:PB_zz})--(\ref{eq:PB_zzbar}) at $\sigma - \bar{\sigma} = 2\pi$ yields
\begin{align}
\{ y_\mu(\sigma + 2\pi), y_\nu(\sigma) \} &\cong 0\, , \qquad
\{ z_\alpha(\sigma + 2\pi), \bar{z}_\beta(\sigma) \}_+ \cong 0\, , \label{eq:wind_zero}\\[4pt]
\{ y_\mu(\sigma + 2\pi), z_\alpha(\sigma) \} &\cong \frac{1}{4\kappa} \left\{ (\Gamma_\mu)_{\alpha\gamma} \bar{\theta}^\gamma(\sigma) + \left[ (\Gamma_\mu)_{\alpha\gamma} \bar{\Psi}_\nu{}^\gamma - (\Gamma_\nu)_{\alpha\gamma} \bar{\Psi}_\mu{}^\gamma \right] x^\nu(\sigma) \right\} \nonumber\\
&\quad + \frac{\pi}{\kappa} \left\{ (\Gamma_\mu)_{\alpha\gamma} \bar{\tilde{N}}^\gamma + \left[ (\Gamma_\mu)_{\alpha\gamma} \bar{\Psi}_\nu{}^\gamma - (\Gamma_\nu)_{\alpha\gamma} \bar{\Psi}_\mu{}^\gamma \right] N^\nu \right\}\, , \label{eq:wind_yz}\\[4pt]
\{ y_\mu(\sigma + 2\pi), \bar{z}_\alpha(\sigma) \} &\cong -\frac{1}{4\kappa} \left\{ (\Gamma_\mu)_{\alpha\gamma} \theta^\gamma(\sigma) + \left[ (\Gamma_\mu)_{\alpha\gamma} \Psi^\gamma{}_\nu - (\Gamma_\nu)_{\alpha\gamma} \Psi^\gamma{}_\mu \right] x^\nu(\sigma) \right\} \nonumber\\
&\quad - \frac{\pi}{\kappa} \left\{ (\Gamma_\mu)_{\alpha\gamma} \tilde{N}^\gamma + \left[ (\Gamma_\mu)_{\alpha\gamma} \Psi^\gamma{}_\nu - (\Gamma_\nu)_{\alpha\gamma} \Psi^\gamma{}_\mu \right] N^\nu \right\}\, , \label{eq:wind_yzbar}\\[4pt]
\{ z_\alpha(\sigma + 2\pi), z_\beta(\sigma) \}_+ &\cong \frac{3\pi}{2\kappa} (\Gamma_\nu)_{\alpha\beta} N^\nu\, , \qquad
\{ \bar{z}_\alpha(\sigma + 2\pi), \bar{z}_\beta(\sigma) \}_+ \cong \frac{3\pi}{2\kappa} (\Gamma_\mu)_{\alpha\beta} N^\mu\, . \label{eq:wind_zz}
\end{align}
Two features deserve special emphasis: (i) the winding anticommutators (\ref{eq:wind_zz}) of the dual fermionic coordinates are governed purely by the {\it bosonic} string winding numbers $N^\mu$; and (ii) even for strictly periodic fermions ($\tilde{N}^\alpha = \bar{\tilde{N}}^\alpha = 0$) at $x^\nu(\sigma) = \theta^\gamma(\sigma) = \bar{\theta}^\gamma(\sigma) = 0$, the mixed brackets (\ref{eq:wind_yz})--(\ref{eq:wind_yzbar}) acquire nontrivial bosonic winding terms proportional to $[(\Gamma_\mu)_{\alpha\gamma}\bar{\Psi}_\nu{}^\gamma - (\Gamma_\nu)_{\alpha\gamma}\bar{\Psi}_\mu{}^\gamma] N^\nu$ and its $\Psi$ counterpart, which are unique to the general unconstrained background!

\subsection{Nonassociativity and graded Jacobiators}

Because the dual brackets (\ref{eq:PB_yz})--(\ref{eq:PB_zbarzbar}) depend explicitly on the initial supercoordinates $(x^\mu, \theta^\alpha, \bar{\theta}^\alpha)$, acting once more with a T-dual coordinate yields non-vanishing nested brackets and violates the graded Jacobi identity, signaling {\it graded nonassociativity} of the dual superspace.

For any three homogeneous functionals $A, B, C$ of Grassmann parities $|A|, |B|, |C|$, the graded Jacobiator is defined by
\begin{equation}\label{eq:Jacobiator_def}
\mathcal{J}(A, B, C) \equiv (-1)^{|A||C|} \{ A, \{ B, C \} \} + (-1)^{|B||A|} \{ B, \{ C, A \} \} + (-1)^{|C||B|} \{ C, \{ A, B \} \}\, .
\end{equation}
At linear order in the coordinate-dependent perturbations, the outer factor in any nested bracket contributes via its zeroth-order momentum part in (\ref{eq:y_prime_can})--(\ref{eq:zbar_prime_can}). Integrating once with respect to $\sigma_1$ gives the elementary action rules
\begin{align}
\{ y_\mu(\sigma_1), x^\nu(\sigma_2) \} &\cong \frac{1}{\kappa} \delta_\mu^\nu H(\sigma_2 - \sigma_1)\, , \label{eq:elem_yx}\\[4pt]
\{ z_\alpha(\sigma_1), \bar{\theta}^\gamma(\sigma_2) \}_+ &\cong -\frac{1}{\kappa} \delta_\alpha^\gamma H(\sigma_2 - \sigma_1)\, , \qquad
\{ \bar{z}_\alpha(\sigma_1), \theta^\gamma(\sigma_2) \}_+ \cong \frac{1}{\kappa} \delta_\alpha^\gamma H(\sigma_2 - \sigma_1)\, . \label{eq:elem_zth}
\end{align}

\paragraph{1. Boson--fermion--fermion triples $(y_\mu, z_\alpha, z_\beta)$ and $(y_\mu, \bar{z}_\alpha, \bar{z}_\beta)$.}
Using (\ref{eq:PB_yz}), (\ref{eq:PB_zz}), and (\ref{eq:elem_yx})--(\ref{eq:elem_zth}), the three nested brackets for $(y_\mu(\sigma_1), z_\alpha(\sigma_2), z_\beta(\sigma_3))$ evaluate to
\begin{align}
\{ y_\mu(\sigma_1), \{ z_\alpha(\sigma_2), z_\beta(\sigma_3) \}_+ \} &\cong \frac{3}{4\kappa^2} (\Gamma_\mu)_{\alpha\beta} \left[ H(\sigma_2 - \sigma_1) - H(\sigma_3 - \sigma_1) \right] H(\sigma_2 - \sigma_3)\, , \label{eq:nest_y_zz}\\[4pt]
\{ z_\alpha(\sigma_2), \{ z_\beta(\sigma_3), y_\mu(\sigma_1) \} \}_+ &\cong -\frac{1}{4\kappa^2} (\Gamma_\mu)_{\alpha\beta} \left[ 2 H(\sigma_2 - \sigma_1) - H(\sigma_2 - \sigma_3) \right] H(\sigma_1 - \sigma_3)\, , \label{eq:nest_z_zy}\\[4pt]
\{ z_\beta(\sigma_3), \{ y_\mu(\sigma_1), z_\alpha(\sigma_2) \} \}_+ &\cong \frac{1}{4\kappa^2} (\Gamma_\mu)_{\alpha\beta} \left[ 2 H(\sigma_3 - \sigma_1) - H(\sigma_3 - \sigma_2) \right] H(\sigma_1 - \sigma_2)\, . \label{eq:nest_z_yz}
\end{align}
With $|y_\mu| = 0$ and $|z_\alpha| = |z_\beta| = 1$ (so $(-1)^{|z_\beta||z_\alpha|} = -1$ in (\ref{eq:Jacobiator_def})), writing $H_{ij} \equiv H(\sigma_i - \sigma_j) = -H_{ji}$ simplifies the full cyclic graded Jacobiator to the completely symmetric combination
\begin{align}\label{eq:Jac_yzz}
\mathcal{J}\!\left(y_\mu(\sigma_1), z_\alpha(\sigma_2), z_\beta(\sigma_3)\right) &= \{ y_\mu(\sigma_1), \{ z_\alpha(\sigma_2), z_\beta(\sigma_3) \}_+ \} + \{ z_\alpha(\sigma_2), \{ z_\beta(\sigma_3), y_\mu(\sigma_1) \} \}_+ \nonumber\\
&\quad - \{ z_\beta(\sigma_3), \{ y_\mu(\sigma_1), z_\alpha(\sigma_2) \} \}_+ \nonumber\\
&\cong -\frac{1}{\kappa^2} (\Gamma_\mu)_{\alpha\beta} \left( H_{12} H_{23} + H_{23} H_{31} + H_{31} H_{12} \right)\, .
\end{align}
In particular, for any three distinct worldsheet points $\sigma_1, \sigma_2, \sigma_3 \in (0, 2\pi)$ (where $H_{12} H_{23} + H_{23} H_{31} + H_{31} H_{12} = -\frac{1}{4}$), (\ref{eq:Jac_yzz}) evaluates to a non-zero constant, while at the closed-string winding configuration $\sigma_2 = \bar{\sigma} + 2\pi$, $\sigma_1 = \sigma_3 = \bar{\sigma}$ (where $H_{12} = -1, H_{23} = 1, H_{31} = 0$; cf.\ Ref.~\cite{NOS2022RR}) we find:
\begin{align}\label{eq:Jac_yzz_special}
\mathcal{J}\!\left(y_\mu(\sigma_1), z_\alpha(\sigma_2), z_\beta(\sigma_3)\right)\Big|_{\text{distinct}} &\cong \frac{1}{4\kappa^2} (\Gamma_\mu)_{\alpha\beta}\, , \nonumber\\[3pt]
\mathcal{J}\!\left(y_\mu(\bar{\sigma}), z_\alpha(\bar{\sigma} + 2\pi), z_\beta(\bar{\sigma})\right) &\cong \frac{1}{\kappa^2} (\Gamma_\mu)_{\alpha\beta}\, .
\end{align}
Identical expressions hold in the barred sector for $(y_\mu(\sigma_1), \bar{z}_\alpha(\sigma_2), \bar{z}_\beta(\sigma_3))$:
\begin{equation}\label{eq:Jac_yzbarzbar_special}
\mathcal{J}\!\left(y_\mu(\sigma_1), \bar{z}_\alpha(\sigma_2), \bar{z}_\beta(\sigma_3)\right) \cong \mathcal{J}\!\left(y_\mu(\sigma_1), z_\alpha(\sigma_2), z_\beta(\sigma_3)\right)\, .
\end{equation}

\paragraph{2. Mixed two-boson/one-fermion triples $(y_{\mu_1}, y_{\mu_2}, z_\alpha)$ and $(y_{\mu_1}, y_{\mu_2}, \bar{z}_\alpha)$ unique to the general background.}
In a constrained background satisfying $(\Gamma_\mu)_{\alpha\gamma}\bar{\Psi}_\nu{}^\gamma = (\Gamma_\mu)_{\alpha\gamma}\Psi^\gamma{}_\nu = 0$, the mixed brackets (\ref{eq:PB_yz})--(\ref{eq:PB_yzbar}) depend only on $\bar{\theta}^\gamma$ and $\theta^\gamma$, so acting with a second bosonic coordinate $y_{\mu_1}$ gives zero. In our {\it general unconstrained background}, however, (\ref{eq:PB_yz})--(\ref{eq:PB_yzbar}) carry explicit $x^\nu$-dependence proportional to $(\Gamma_{[\mu_2})_{\alpha\gamma}\bar{\Psi}_{\nu]}{}^\gamma$ and $(\Gamma_{[\mu_2})_{\alpha\gamma}\Psi^\gamma{}_{\nu]}$! Applying (\ref{eq:elem_yx}) therefore generates a new class of non-vanishing nested brackets:
\begin{align}
\{ y_{\mu_1}(\sigma_1), \{ y_{\mu_2}(\sigma_2), z_\alpha(\sigma_3) \} \} &\cong \frac{1}{4\kappa^2} \left[ (\Gamma_{\mu_2})_{\alpha\gamma} \bar{\Psi}_{\mu_1}{}^\gamma - (\Gamma_{\mu_1})_{\alpha\gamma} \bar{\Psi}_{\mu_2}{}^\gamma \right] \nonumber\\
&\quad \times \left[ 2 H(\sigma_2 - \sigma_1) - H(\sigma_3 - \sigma_1) \right] H(\sigma_2 - \sigma_3)\, , \label{eq:nest_yyz}\\[4pt]
\{ y_{\mu_1}(\sigma_1), \{ y_{\mu_2}(\sigma_2), \bar{z}_\alpha(\sigma_3) \} \} &\cong -\frac{1}{4\kappa^2} \left[ (\Gamma_{\mu_2})_{\alpha\gamma} \Psi^\gamma{}_{\mu_1} - (\Gamma_{\mu_1})_{\alpha\gamma} \Psi^\gamma{}_{\mu_2} \right] \nonumber\\
&\quad \times \left[ 2 H(\sigma_2 - \sigma_1) - H(\sigma_3 - \sigma_1) \right] H(\sigma_2 - \sigma_3)\, . \label{eq:nest_yyzbar}
\end{align}
Since $\{y_{\mu_1}, y_{\mu_2}\} \cong 0$ and all graded signs $(-1)^{|A||C|}$ equal $+1$ for two even and one odd variable, the full cyclic graded Jacobiators simplify neatly to
\begin{align}
\mathcal{J}\!\left(y_{\mu_1}(\sigma_1), y_{\mu_2}(\sigma_2), z_\alpha(\sigma_3)\right) &\cong -\frac{1}{2\kappa^2} \left[ (\Gamma_{\mu_2})_{\alpha\gamma} \bar{\Psi}_{\mu_1}{}^\gamma - (\Gamma_{\mu_1})_{\alpha\gamma} \bar{\Psi}_{\mu_2}{}^\gamma \right] \nonumber\\
&\quad \times \left( H_{12} H_{23} + H_{23} H_{31} + H_{31} H_{12} \right)\, , \label{eq:Jac_yyz}\\[4pt]
\mathcal{J}\!\left(y_{\mu_1}(\sigma_1), y_{\mu_2}(\sigma_2), \bar{z}_\alpha(\sigma_3)\right) &\cong \frac{1}{2\kappa^2} \left[ (\Gamma_{\mu_2})_{\alpha\gamma} \Psi^\gamma{}_{\mu_1} - (\Gamma_{\mu_1})_{\alpha\gamma} \Psi^\gamma{}_{\mu_2} \right] \nonumber\\
&\quad \times \left( H_{12} H_{23} + H_{23} H_{31} + H_{31} H_{12} \right)\, . \label{eq:Jac_yyzbar}
\end{align}
Evaluating (\ref{eq:Jac_yyz})--(\ref{eq:Jac_yyzbar}) for any three distinct points $\sigma_1, \sigma_2, \sigma_3 \in (0, 2\pi)$ and at the winding configuration $\sigma_2 = \bar{\sigma} + 2\pi$, $\sigma_1 = \sigma_3 = \bar{\sigma}$ gives the non-vanishing constant Grassmann-odd associators
\begin{align}
\mathcal{J}\!\left(y_{\mu_1}(\sigma_1), y_{\mu_2}(\sigma_2), z_\alpha(\sigma_3)\right)\Big|_{\text{distinct}} &\cong \frac{1}{8\kappa^2} \left[ (\Gamma_{\mu_2})_{\alpha\gamma} \bar{\Psi}_{\mu_1}{}^\gamma - (\Gamma_{\mu_1})_{\alpha\gamma} \bar{\Psi}_{\mu_2}{}^\gamma \right]\, , \label{eq:Jac_yyz_ord}\\[4pt]
\mathcal{J}\!\left(y_{\mu_1}(\bar{\sigma}), y_{\mu_2}(\bar{\sigma} + 2\pi), z_\alpha(\bar{\sigma})\right) &\cong \frac{1}{2\kappa^2} \left[ (\Gamma_{\mu_2})_{\alpha\gamma} \bar{\Psi}_{\mu_1}{}^\gamma - (\Gamma_{\mu_1})_{\alpha\gamma} \bar{\Psi}_{\mu_2}{}^\gamma \right]\, , \label{eq:Jac_yyz_wind}
\end{align}
and minus the analogous $\Psi^\gamma{}_\mu$ expressions for $\bar{z}_\alpha$. All remaining graded Jacobiators---namely $(y_{\mu_1}, y_{\mu_2}, y_{\mu_3})$, $(y_\mu, z_\alpha, \bar{z}_\beta)$, and all purely fermionic triples $(z_\alpha, z_\beta, z_\gamma)$, $(\bar{z}_\alpha, \bar{z}_\beta, \bar{z}_\gamma)$, $(z_\alpha, z_\beta, \bar{z}_\gamma)$, $(z_\alpha, \bar{z}_\beta, \bar{z}_\gamma)$---vanish identically at linear order because $\{y_\mu, y_\nu\} = \{z_\alpha, \bar{z}_\beta\}_+ = 0$ and $\{z_\alpha, z_\beta\}_+, \{\bar{z}_\alpha, \bar{z}_\beta\}_+$ depend solely on $x^\mu$.

\section{Conclusion}

In this paper we performed a complete analysis of combined bosonic and fermionic T-dualization of the type II superstring in the pure spinor formulation in the presence of Rarita-Schwinger gravitino fields $\bar{E}_\mu{}^\alpha(\theta) = \bar{\Psi}_\mu{}^\alpha + (\Gamma_\mu \theta)_\gamma f^{\gamma\alpha}$ and $E^\alpha{}_\mu(\bar{\theta}) = \Psi^\alpha{}_\mu + (\Gamma_\mu \bar{\theta})_\gamma f^{\alpha\gamma}$ linearly dependent on the fermionic coordinates $\theta^\alpha, \bar{\theta}^\alpha$, while keeping all constant background fields $(\Pi_{+\mu\nu}, \Psi^\alpha{}_\mu, \bar{\Psi}_\mu{}^\alpha, f^{\alpha\beta})$ completely general and unconstrained. Working to linear order in the $\theta,\bar{\theta}$-dependent perturbations after integrating out the fermionic momenta $\pi_\alpha, \bar{\pi}_\alpha$ and adding a general BRST gauge-fixing term $S_{gf}$ with matrix $\alpha^{\alpha\beta}$, we investigated both sequential T-duality paths as well as the resulting dual phase-space algebra.

Along Path~1 ($S \to {}^b S \to {}^{bf} S$), bosonic T-duality maps the initial local theory into a {\it local} bosonic T-dual action ${}^b S$ in which the dual RR bispinor ${}^b F^{\alpha\beta}(\theta,\bar{\theta})$ acquires linear dependence on $\theta^\alpha, \bar{\theta}^\alpha$ around the non-antisymmetric improved constant RR matrix $\bar{f}^{\alpha\beta} = f^{\alpha\beta} + \frac{1}{2}\Psi^\alpha{}_\mu \Theta_-^{\mu\nu}\bar{\Psi}_\nu{}^\beta$. Subsequent generalized Buscher fermionic T-dualization introduces invariant fermionic coordinates $\Delta U^\alpha, \Delta \bar{U}^\alpha$ and local fermionic $\beta$-functions, mapping the theory into the non-local fully dualized action ${}^{bf} S$. Along Path~2 ($S \to {}^f S \to {}^{fb} S$), by contrast, the theory becomes {\it non-local already at the first step} ${}^f S$; moreover, because $(\Gamma_\mu)_{\alpha\beta}\Psi^\beta{}_\nu$ and $(\Gamma_\mu)_{\alpha\beta}\bar{\Psi}_\nu{}^\beta$ are kept general, the non-local arguments $\Delta U_f^{(0)}(x,z)$ and $\Delta \bar{U}_f^{(0)}(x,\bar{z})$ in ${}^f S$ retain explicit chiral integrals of $\partial_\pm x^\mu$. During the second step ${}^f S \to {}^{fb} S$, these chiral integrals shift $f^{\alpha\beta} \to \bar{f}^{\alpha\beta}$ inside $\Delta U^{(0)}, \Delta \bar{U}^{(0)}$ and generate chiral bosonic variation terms $\beta_{\pm\mu}^{fb}$ that cancel the gravitino-contracted fermionic $\beta$-functions identically. Using four exact Grassmann Sherman-Morrison-Woodbury identities connecting $\Theta_-^{\mu\nu}$, $\breve{\Theta}_-^{\mu\nu}$, $(f^{-1})_{\alpha\beta}$, and $(\bar{f}^{-1})_{\alpha\beta}$, we proved that bosonic and fermionic T-dualities commute completely---yielding ${}^{bf} S = {}^{fb} S$, identical dual background superfields, and identical coordinate transformation laws---and reduce smoothly to the constrained model when gamma-tracelessness conditions are imposed.

At the canonical level, expressing the spatial derivatives $(y'_\mu, z'_\alpha, \bar{z}'_\alpha)$ in terms of the initial phase-space variables revealed that all worldsheet time derivatives $\partial_\tau$ cancel into the canonical momenta. Integrating the equal-$\tau$ graded Poisson brackets twice showed that while $\{y_\mu, y_\nu\} = \{z_\alpha, \bar{z}_\beta\}_+ = 0$, the dual fermionic coordinates become {\it non-anticommutative}, $\{z_\alpha(\sigma), z_\beta(\bar{\sigma})\}_+ \cong \frac{3}{4\kappa}(\Gamma_\nu)_{\alpha\beta}[x^\nu(\sigma) - x^\nu(\bar{\sigma})]H(\sigma - \bar{\sigma})$ (and identically for $\bar{z}_\alpha$), with $2\pi$-winding anticommutators $\frac{3\pi}{2\kappa}(\Gamma_\nu)_{\alpha\beta} N^\nu$ controlled by the bosonic winding numbers. Furthermore, the mixed brackets $\{y_\mu, z_\alpha\}$ and $\{y_\mu, \bar{z}_\alpha\}$ are non-zero and acquire additional $x^\nu$-linear and $N^\nu$-winding contributions proportional to $(\Gamma_{[\mu})_{\alpha\gamma}\bar{\Psi}_{\nu]}{}^\gamma$ and $(\Gamma_{[\mu})_{\alpha\gamma}\Psi^\gamma{}_{\nu]}$ in the general background. Finally, computing the graded Jacobiators demonstrated that the T-dual superspace is {\it nonassociative}, featuring both constant boson-fermion-fermion associators $\mathcal{J}(y_\mu, z_\alpha, z_\beta) \propto \frac{1}{\kappa^2}(\Gamma_\mu)_{\alpha\beta}$ and a novel class of Grassmann-odd two-boson/one-fermion associators $\mathcal{J}(y_{\mu_1}, y_{\mu_2}, z_\alpha) \propto \frac{1}{\kappa^2}[(\Gamma_{\mu_2})_{\alpha\gamma}\bar{\Psi}_{\mu_1}{}^\gamma - (\Gamma_{\mu_1})_{\alpha\gamma}\bar{\Psi}_{\mu_2}{}^\gamma]$ (and its $\Psi$ counterpart for $\bar{z}_\alpha$) that exist exclusively when the constant gravitino fields are unconstrained.

Interpreted from the String Swampland perspective \cite{Vafa2005Swampland,OoguriVafa2006,BrennanCartaVafa2017,Palti2019Swampland,vanBeest2022Swampland,AgmonBedroyaKangVafa2022}, our results uncover a clear dichotomy between universal worldsheet T-duality properties that survive off-shell into the Swampland and sharp algebraic obstructions that diagnose departures from the on-shell target-space supergravity equations of motion \cite{DNO_RS_Consist}. On the one hand, even though keeping $(\Pi_{+\mu\nu}, \Psi^\alpha{}_\mu, \bar{\Psi}_\mu{}^\alpha, f^{\alpha\beta})$ unconstrained places the starting configuration outside the strict on-shell pure spinor supergravity Landscape (analogous to the unconstrained RR model of Ref.~\cite{ON2022GeneralRR} and reminiscent of partially off-shell worldsheet deformations \cite{Arutyunov2016GSE,WulffTseytlin2016,SakamotoSakataniYoshida2017,BenitezRivelles2019}), generalized Buscher T-duality remains completely invertible and the commutativity of bosonic and fermionic T-dualities, ${}^{bf} S = {}^{fb} S$, holds {\it identically} without requiring on-shell background field equations. Likewise, the fundamental fermionic non-anticommutativity (\ref{eq:PB_zz})--(\ref{eq:PB_zbarzbar}) ($\{z_\alpha, z_\beta\}_+ \propto (\Gamma_\nu)_{\alpha\beta} \Delta x^\nu$, or $(\Gamma_\nu)_{\alpha\beta} N^\nu$ for winding strings) and the constant boson-fermion-fermion Jacobiators (\ref{eq:Jac_yzz}) are completely insensitive to the gamma-trace components of $\Psi^\alpha{}_\mu$ and $\bar{\Psi}_\mu{}^\alpha$, showing that T-dual fermionic non-anticommutativity is a robust kinematic feature of the superspace coupling (\ref{eq:D_E_relations}). On the other hand, violating the on-shell supergravity constraints leaves three unmistakable ``Swampland signatures'' in the non-geometric T-dual phase space \cite{Plauschinn2019Review,BlumenhagenFuchsPlauschinn2017,Plauschinn2021Swampland}: (i)~non-local fermionic coordinate dependence is induced directly in the un-improved dual NS-NS tensor ${}^{bf}\Pi_+^{\mu\nu} = \frac{1}{4}\bar{\Theta}_-^{\mu\nu}(\Delta U^{(0)},\Delta\bar{U}^{(0)})$ in (\ref{eq:bf_Pi}) alongside chiral bosonic $\beta_{\pm\mu}^{fb}$ variations along Path~2; (ii)~the mixed dual brackets $\{y_\mu, z_\alpha\}$ and $\{y_\mu, \bar{z}_\alpha\}$ in (\ref{eq:PB_yz})--(\ref{eq:wind_yzbar}) acquire anomalous $x^\nu$-linear and bosonic winding-number ($N^\nu$) deformations proportional to $(\Gamma_{[\mu})_{\alpha\gamma}\bar{\Psi}_{\nu]}{}^\gamma$ and $(\Gamma_{[\mu})_{\alpha\gamma}\Psi^\gamma{}_{\nu]}$, tying unconstrained gravitino couplings directly to winding-mode deformations (echoing the interplay between gravitino parameters and Kaluza-Klein/winding towers in Swampland gravitino conjectures \cite{CribioriLuestScalisi2021,CastellanoFont2021}); and (iii)~an entirely new Grassmann-odd two-boson/one-fermion nonassociative sector, $\mathcal{J}(y_{\mu_1}, y_{\mu_2}, z_\alpha)$ and $\mathcal{J}(y_{\mu_1}, y_{\mu_2}, \bar{z}_\alpha)$ in (\ref{eq:Jac_yyz})--(\ref{eq:Jac_yyz_wind}), is switched on exclusively off-shell. Remarkably, all three anomalous structures vanish simultaneously once the on-shell gamma-tracelessness conditions $(\Gamma_\mu)_{\alpha\beta}\Psi^\beta{}_\nu = (\Gamma_\mu)_{\alpha\beta}\bar{\Psi}_\nu{}^\beta = 0$ are imposed \cite{DNO_RS_Consist}, demonstrating that the vanishing of the Grassmann-odd graded Jacobiators $\mathcal{J}(y_{\mu_1}, y_{\mu_2}, z_\alpha) = \mathcal{J}(y_{\mu_1}, y_{\mu_2}, \bar{z}_\alpha) = 0$ serves as a direct dual-phase-space algebraic criterion separating consistent on-shell Landscape backgrounds from unconstrained off-shell deformations in the Swampland.

A natural direction for future investigation is to formulate simultaneous bosonic and fermionic T-dualization of this $\theta,\bar{\theta}$-dependent Rarita-Schwinger model within {\it double superspace} spanned by the doubled supercoordinate $Z^M = (x^\mu, \theta^\alpha, \bar{\theta}^\alpha, y_\mu, z_\alpha, \bar{z}_\alpha)^T$, extending the $O(d,d)$ double space framework recently developed for constant and $x^\mu$-dependent RR backgrounds \cite{NS2017DoubleSpace,NS2019SecondOrder,NO2024DoubleSpacePRD,Nikolic2026Simultaneous,DNO2026Double}. In such a formulation, T-duality acts as a coordinate permutation encoded by chirality-dependent $6 \times 6$ block generalized supermetrics $\mathcal{H}_{\pm MN}$ coupled to double currents $J_{\pm M}$ generated directly by the local fermionic $\beta$-functions derived here.

\appendix

\section{Derivation of local fermionic and bosonic \texorpdfstring{$\beta^\pm$}{beta} functions}

In this appendix we derive the local fermionic $\beta$-functions (\ref{eq:betap_bf})--(\ref{eq:betabarm_bf}) and (\ref{eq:betap_f})--(\ref{eq:betabarm_f}), as well as the Path~2 chiral bosonic variation terms (\ref{eq:beta_bos_fb}), using the worldsheet antisymmetrization and partial integration prescription of Appendix~A of Ref.~\cite{NOS2022RR} (see also Ref.~\cite{ON2022GeneralRR}).

Consider a general worldsheet action term containing an infinitesimal coordinate-dependent factor $\Phi$ between light-cone derivatives $\partial_+ A$ and $\partial_- B$, where $A, \Phi, B$ have arbitrary homogeneous Grassmann parities. Decomposing the derivative product in worldsheet coordinates $\xi^m = (\tau, \sigma)$ with $\eta^{00} = -\eta^{11} = 1$ and $\epsilon^{10} = -\epsilon^{01} = 1$, the prescription of Ref.~\cite{NOS2022RR} retains the shift-invariant antisymmetric contribution $\epsilon^{mn} (\partial_m A) (\delta \Phi) (\partial_n B)$, which in light-cone indices $m, n \in \{+, -\}$ corresponds to $\epsilon^{+-} = +\frac{1}{2}$, $\epsilon^{-+} = -\frac{1}{2}$ (note that in the general unconstrained RR analysis without global shift isometry \cite{ON2022GeneralRR}, retaining the full non-antisymmetrized worldsheet derivative coupling yields path-dependent $N(\kappa^\pm)$ kernels that reduce directly to the local $\beta^\pm$ functions once this shift-invariant antisymmetric worldsheet sector $\epsilon^{mn}(\partial_m A)(\delta\Phi)(\partial_n B)$ is isolated). Symmetrizing via $\epsilon^{mn} = -\epsilon^{nm}$ and integrating $\partial_m$ by parts (noting that $\partial_m$ is Grassmann-even, dropping surface terms for trivial worldsheet topology, and using $\epsilon^{mn} \partial_m \partial_n A = \epsilon^{mn} \partial_m \partial_n B = 0$), we obtain the master identity
\begin{align}\label{eq:master_IBP}
\int_{\Sigma} d^2\xi \, (\partial_+ A) \, (\delta \Phi) \, (\partial_- B)
&\longrightarrow \int_{\Sigma} d^2\xi \left[ \frac{1}{2} \epsilon^{mn} (\partial_m A) \, (\delta \Phi) \, (\partial_n B) - \frac{1}{2} \epsilon^{mn} (\partial_n A) \, (\delta \Phi) \, (\partial_m B) \right] \nonumber\\
&= -\frac{1}{2} \int_{\Sigma} d^2\xi \, \epsilon^{mn} \left[ A \, (\partial_m \delta \Phi) \, (\partial_n B) - (\partial_n A) \, (\partial_m \delta \Phi) \, B \right]\, ,
\end{align}
which preserves the exact left-to-right Grassmann ordering of $A$, $\partial_m \delta \Phi$, and $B$.

\paragraph{1. Local fermionic $\beta$-functions.}
In both (\ref{eq:bS_aux_1}) (where $V_m^{(0)\mu} = \partial_m \Delta V^{(0)\mu}$) and (\ref{eq:Saux_f_1}) (where $\Delta V^{(0)\mu}$ is simply $x^\mu$), the $\Delta U, \Delta \bar{U}$-dependent part of $S_{aux}/\kappa$ has the form
\begin{equation}\label{eq:S1_app}
\frac{S_{aux}^{(1)}}{\kappa} = \frac{1}{2} \int_{\Sigma} d^2\xi \left[ (\partial_+ X^\mu) \, \Delta U^\gamma (\Gamma_\mu)_{\gamma\beta} \, (\partial_- \Theta^\beta) + (\partial_+ \bar{\Theta}^\alpha) \, (\Gamma_\nu)_{\alpha\gamma} \Delta \bar{U}^\gamma \, (\partial_- X^\nu) \right]\, ,
\end{equation}
where $X^\mu$ ($= \Delta V^{(0)\mu}$ in Path~1, or $x^\mu$ in Path~2) is Grassmann-even, while $\Theta^\beta = \Delta U^{(0)\beta} + \Psi^\beta{}_\rho X^\rho$ and $\bar{\Theta}^\alpha = \Delta \bar{U}^{(0)\alpha} + X^\rho \bar{\Psi}_\rho{}^\alpha$ are Grassmann-odd.
\begin{itemize}
\item Varying $\Delta U^\gamma \to \Delta U^\gamma + \delta \Delta U^\gamma$ (with $\partial_m \delta \Delta U^\gamma = \delta u_m^\gamma$) and applying (\ref{eq:master_IBP}) with $A = X^\mu$ (even), $\delta \Phi = (\delta \Delta U^\gamma)(\Gamma_\mu)_{\gamma\beta}$ (odd), and $B = \Theta^\beta$ (odd) gives
\begin{align}\label{eq:var_DeltaU_app}
\delta_{\Delta U} \left( \frac{S_{aux}^{(1)}}{\kappa} \right) &= -\frac{1}{4} \int_{\Sigma} d^2\xi \, \epsilon^{mn} \left[ X^\mu (\delta u_m^\gamma) (\Gamma_\mu)_{\gamma\beta} (\partial_n \Theta^\beta) - (\partial_n X^\mu) (\delta u_m^\gamma) (\Gamma_\mu)_{\gamma\beta} \Theta^\beta \right] \nonumber\\
&= +\frac{1}{4} \int_{\Sigma} d^2\xi \, \epsilon^{mn} (\Gamma_\mu)_{\gamma\beta} \left[ X^\mu \partial_n \Theta^\beta - (\partial_n X^\mu) \Theta^\beta \right] \delta u_m^\gamma\, ,
\end{align}
where moving Grassmann-odd $\delta u_m^\gamma$ to the right past the Grassmann-odd bracket $[X^\mu \partial_n \Theta^\beta - (\partial_n X^\mu)\Theta^\beta]$ flipped the overall sign from $-\frac{1}{4}$ to $+\frac{1}{4}$. Expanding in light-cone indices $m,n \in \{+,-\}$ with $\epsilon^{+-} = +\frac{1}{2}$ and $\epsilon^{-+} = -\frac{1}{2}$ produces $\int d^2\xi \left( \beta_{+\gamma} \delta u_+^\gamma + \beta_{-\gamma} \delta u_-^\gamma \right)$, giving (\ref{eq:betap_bf})--(\ref{eq:betam_bf}) and (\ref{eq:betap_f})--(\ref{eq:betam_f}).

\item Varying $\Delta \bar{U}^\gamma \to \Delta \bar{U}^\gamma + \delta \Delta \bar{U}^\gamma$ (with $\partial_m \delta \Delta \bar{U}^\gamma = \delta \bar{u}_m^\gamma$) and applying (\ref{eq:master_IBP}) with $A = \bar{\Theta}^\alpha$ (odd), $\delta \Phi = (\Gamma_\nu)_{\alpha\gamma} \delta \Delta \bar{U}^\gamma$ (odd), and $B = X^\nu$ (even) gives
\begin{align}\label{eq:var_DeltaUbar_app}
\delta_{\Delta \bar{U}} \left( \frac{S_{aux}^{(1)}}{\kappa} \right) &= -\frac{1}{4} \int_{\Sigma} d^2\xi \, \epsilon^{mn} \left[ \bar{\Theta}^\alpha (\Gamma_\nu)_{\alpha\gamma} (\delta \bar{u}_m^\gamma) (\partial_n X^\nu) - (\partial_n \bar{\Theta}^\alpha) (\Gamma_\nu)_{\alpha\gamma} (\delta \bar{u}_m^\gamma) X^\nu \right] \nonumber\\
&= +\frac{1}{4} \int_{\Sigma} d^2\xi \, \epsilon^{mn} \, \delta \bar{u}_m^\gamma \, (\Gamma_\nu)_{\gamma\alpha} \left[ \bar{\Theta}^\alpha (\partial_n X^\nu) - (\partial_n \bar{\Theta}^\alpha) X^\nu \right]\, ,
\end{align}
where moving Grassmann-odd $\delta \bar{u}_m^\gamma$ to the left past Grassmann-odd $\bar{\Theta}^\alpha$ (and $\partial_n \bar{\Theta}^\alpha$) flipped $-\frac{1}{4}$ to $+\frac{1}{4}$, and we used $(\Gamma_\nu)_{\alpha\gamma} = (\Gamma_\nu)_{\gamma\alpha}$. Expanding in light-cone indices $m,n \in \{+,-\}$ with $\epsilon^{+-} = +\frac{1}{2}$ and $\epsilon^{-+} = -\frac{1}{2}$ yields $\int d^2\xi \left( \delta \bar{u}_+^\gamma \bar{\beta}_{+\gamma} + \delta \bar{u}_-^\gamma \bar{\beta}_{-\gamma} \right)$, reproducing (\ref{eq:betabarp_bf})--(\ref{eq:betabarm_bf}) and (\ref{eq:betabarp_f})--(\ref{eq:betabarm_f}).
\end{itemize}

\paragraph{2. Chiral bosonic variation terms in Path~2.}
In (\ref{eq:fS_aux}), $\Delta \bar{\mathcal{U}}^{(0)\alpha}(v_+, \bar{z})$ depends on $v_+^\mu$ through $-\Phi_+^\mu \bar{\Psi}_\mu{}^\alpha$ with $\Phi_+^\mu = \int_P d\xi^+ v_+^\mu$ ($\partial_+ \Phi_+^\mu = v_+^\mu$, $\partial_- \Phi_+^\mu = 0$), while $\Delta \mathcal{U}^{(0)\alpha}(v_-, z)$ depends on $v_-^\nu$ through $-\Psi^\alpha{}_\nu \Phi_-^\nu$ with $\Phi_-^\nu = \int_P d\xi^- v_-^\nu$ ($\partial_+ \Phi_-^\nu = 0$, $\partial_- \Phi_-^\nu = v_-^\nu$). Noting that on zeroth-order solutions $\partial_+ \bar{z}_\delta f^{\delta\gamma} = \partial_+ \bar{\Theta}^{(0)\gamma}$ and $-f^{\beta\delta}\partial_- z_\delta = \partial_- \Theta^{(0)\beta}$, applying (\ref{eq:master_IBP}) to $\delta \Phi_+^\mu$ gives only the $m = +, n = -$ term ($\epsilon^{+-} = +\frac{1}{2}$):
\begin{align}\label{eq:var_Phip_app}
\delta_{\Phi_+} \left( \frac{{}^f S_{aux}}{\kappa} \right) &= \frac{1}{8} \int_{\Sigma} d^2\xi \Big[ \bar{\Theta}^{(0)\gamma} (\Gamma_\nu)_{\gamma\alpha} (\delta v_+^\mu \bar{\Psi}_\mu{}^\alpha) (\partial_- \Delta V^{(0)\nu}) \nonumber\\
&\quad - (\partial_- \bar{\Theta}^{(0)\gamma}) (\Gamma_\nu)_{\gamma\alpha} (\delta v_+^\mu \bar{\Psi}_\mu{}^\alpha) \Delta V^{(0)\nu} \Big] \nonumber\\
&= -\frac{1}{8} \int_{\Sigma} d^2\xi \, \delta v_+^\mu \, \bar{\Psi}_\mu{}^\alpha (\Gamma_\nu)_{\alpha\gamma} \left[ \bar{\Theta}^{(0)\gamma} (\partial_- \Delta V^{(0)\nu}) - (\partial_- \bar{\Theta}^{(0)\gamma}) \Delta V^{(0)\nu} \right] \nonumber\\
&= -\int_{\Sigma} d^2\xi \, \delta v_+^\mu \, \bar{\Psi}_\mu{}^\alpha \bar{\beta}_{+\alpha}^{bf}\, ,
\end{align}
where moving Grassmann-odd $\bar{\Psi}_\mu{}^\alpha$ past Grassmann-odd $\bar{\Theta}^{(0)\gamma}$ gave the minus sign. Similarly, applying (\ref{eq:master_IBP}) to $\delta \Phi_-^\nu$ gives only the $m = -, n = +$ term ($\epsilon^{-+} = -\frac{1}{2}$):
\begin{align}\label{eq:var_Phim_app}
\delta_{\Phi_-} \left( \frac{{}^f S_{aux}}{\kappa} \right) &= -\frac{1}{8} \int_{\Sigma} d^2\xi \, \delta v_-^\nu \, \Psi^\alpha{}_\nu (\Gamma_\mu)_{\alpha\beta} \left[ \Delta V^{(0)\mu} \partial_+ \Theta^{(0)\beta} - (\partial_+ \Delta V^{(0)\mu}) \Theta^{(0)\beta} \right] \nonumber\\
&= +\int_{\Sigma} d^2\xi \, \delta v_-^\nu \, \Psi^\alpha{}_\nu \beta_{-\alpha}^{bf} = -\int_{\Sigma} d^2\xi \, \delta v_-^\nu \, \beta_{-\alpha}^{bf} \Psi^\alpha{}_\nu\, ,
\end{align}
establishing (\ref{eq:beta_bos_fb}).

\section{Integration of \texorpdfstring{$\sigma$}{sigma}-derivative graded Poisson brackets}

To extract equal-$\tau$ graded Poisson brackets $\{X(\sigma), Y(\bar{\sigma})\}$ from brackets between their $\sigma$-derivatives $\{\partial_{\sigma_1} X(\sigma_1), \partial_{\sigma_2} Y(\sigma_2)\}$, we integrate over $\sigma_1 \in [\sigma_0, \sigma]$ and $\sigma_2 \in [\bar{\sigma}_0, \bar{\sigma}]$ \cite{DNS2014Canonical,NO2018Fortschr,NOS2022RR}:
\begin{align}\label{eq:double_int_def}
\{ \Delta X(\sigma_0, \sigma), \Delta Y(\bar{\sigma}_0, \bar{\sigma}) \} &= \int_{\sigma_0}^\sigma d\sigma_1 \int_{\bar{\sigma}_0}^{\bar{\sigma}} d\sigma_2 \, \{ \partial_{\sigma_1} X(\sigma_1), \partial_{\sigma_2} Y(\sigma_2) \} \nonumber\\
&= \{ X(\sigma), Y(\bar{\sigma}) \} - \{ X(\sigma), Y(\bar{\sigma}_0) \} \nonumber\\
&\quad - \{ X(\sigma_0), Y(\bar{\sigma}) \} + \{ X(\sigma_0), Y(\bar{\sigma}_0) \}\, ,
\end{align}
where $\Delta X(\sigma_0, \sigma) \equiv X(\sigma) - X(\sigma_0)$. Introducing the $2\pi$-periodic Dirac delta function $\delta(s) = \frac{1}{2\pi}\sum_{n\in\mathbb{Z}} e^{ins}$ and its odd anti-derivative step function
\begin{equation}\label{eq:H_def}
H(x) \equiv \int_0^x ds \, \delta(s) = \frac{1}{2\pi} \sum_{n \in \mathbb{Z}} \int_0^x ds \, e^{ins} =
\begin{cases}
0 & \text{if } x = 0\, , \\
\frac{1}{2} & \text{if } 0 < x < 2\pi\, , \\
1 & \text{if } x = 2\pi\, ,
\end{cases}
\qquad H(-x) = -H(x)\, ,
\end{equation}
any $\sigma$-derivative bracket brought (via $f(\sigma_2)\delta(\sigma_1 - \sigma_2) = f(\sigma_1)\delta(\sigma_1 - \sigma_2)$ and $g(\sigma_2)\partial_{\sigma_2}\delta(\sigma_2 - \sigma_1) = -g(\sigma_1)\partial_{\sigma_1}\delta(\sigma_1 - \sigma_2) - g'(\sigma_1)\delta(\sigma_1 - \sigma_2)$) to the canonical form
\begin{equation}\label{eq:B_canonical_deriv}
\{ \partial_{\sigma_1} X(\sigma_1), \partial_{\sigma_2} Y(\sigma_2) \} = K'(\sigma_1) \delta(\sigma_1 - \sigma_2) + L(\sigma_1) \partial_{\sigma_1} \delta(\sigma_1 - \sigma_2)
\end{equation}
integrates twice by parts in (\ref{eq:double_int_def}) to yield
\begin{equation}\label{eq:B_canonical_int}
\{ X(\sigma), Y(\bar{\sigma}) \} = -\left[ K(\sigma) - K(\bar{\sigma}) + L(\bar{\sigma}) \right] H(\sigma - \bar{\sigma})\, .
\end{equation}

In particular, all derivative brackets in Section~5.2 consist of linear combinations of the two elementary building blocks:
\begin{enumerate}
\item For $I_1(\sigma_1, \sigma_2) = -F'(\sigma_1)\delta(\sigma_1 - \sigma_2) + F(\sigma_1)\partial_{\sigma_1}\delta(\sigma_1 - \sigma_2)$, setting $K = -F$ and $L = F$ in (\ref{eq:B_canonical_int}) gives
\begin{equation}\label{eq:B_block1}
I_1(\sigma_1, \sigma_2) \quad \Longrightarrow \quad \left[ F(\sigma) - 2 F(\bar{\sigma}) \right] H(\sigma - \bar{\sigma})\, .
\end{equation}
\item For $I_2(\sigma_1, \sigma_2) = -F'(\sigma_2)\delta(\sigma_2 - \sigma_1) + F(\sigma_2)\partial_{\sigma_2}\delta(\sigma_2 - \sigma_1)$, rewriting at $\sigma_1$ gives $-2F'(\sigma_1)\delta(\sigma_1 - \sigma_2) - F(\sigma_1)\partial_{\sigma_1}\delta(\sigma_1 - \sigma_2)$ (i.e.\ $K = -2F$, $L = -F$), which integrates via (\ref{eq:B_canonical_int}) (or directly by exchanging $\sigma \leftrightarrow \bar{\sigma}$ in (\ref{eq:B_block1}) and using $H(\bar{\sigma} - \sigma) = -H(\sigma - \bar{\sigma})$) to
\begin{equation}\label{eq:B_block2}
I_2(\sigma_1, \sigma_2) \quad \Longrightarrow \quad \left[ 2 F(\sigma) - F(\bar{\sigma}) \right] H(\sigma - \bar{\sigma})\, .
\end{equation}
\end{enumerate}
Applying (\ref{eq:B_block2}) to (\ref{eq:PB_deriv_yz}) immediately yields (\ref{eq:PB_yz})--(\ref{eq:PB_yzbar}), while summing (\ref{eq:B_block2}) and (\ref{eq:B_block1}) for $F(\sigma) = x^\nu(\sigma)$ in (\ref{eq:PB_deriv_zz}) produces $\left([2x^\nu(\sigma) - x^\nu(\bar{\sigma})] + [x^\nu(\sigma) - 2x^\nu(\bar{\sigma})]\right) H(\sigma - \bar{\sigma}) = 3\left[x^\nu(\sigma) - x^\nu(\bar{\sigma})\right] H(\sigma - \bar{\sigma})$, confirming (\ref{eq:PB_zz})--(\ref{eq:PB_zbarzbar}). Similarly, single integration over $\sigma_1 \in [\sigma_0, \sigma_1]$ of $\{\partial_{\sigma_1} X(\sigma_1), Z(\sigma_2)\} = c \, \delta(\sigma_1 - \sigma_2)$ yields $\{X(\sigma_1), Z(\sigma_2)\} = c \, H(\sigma_1 - \sigma_2) = -c \, H(\sigma_2 - \sigma_1)$, which gives (\ref{eq:elem_yx})--(\ref{eq:elem_zth}).

\end{document}